\documentclass[9pt,twocolumn,twoside]{opticajnl}
\journal{opticajournal} % use for journal or Optica Open submissions

\setboolean{shortarticle}{false}
\usepackage{lineno}
\usepackage{multicol} % Used for the two-column layout of the document
\usepackage{textcomp}

\title{Origins of noise robustness in binary-amplitude wavefront shaping}

\author[1]{Hakan Alıcı}
\author[1, 2, *]{Hasan Yılmaz}

\affil[1]{Institute of Materials Science and Nanotechnology, National Nanotechnology Research Center (UNAM), Bilkent University, 06800 Ankara, Turkey}
\affil[2]{Department of Electrical and Computer Engineering, Saint Louis University, St. Louis, MO 63103, USA}
\affil[*]{hasan.yilmaz@slu.edu}

\begin{abstract}
Binary-amplitude wavefront shaping provides a simple and fast route to controlling light transport through scattering media, but its performance can be strongly limited by measurement noise. Here, we show that noise robustness is governed by how the input channels are modulated. Global modulation, in which all input channels are modulated simultaneously, produces a differential-intensity magnitude between complementary measurements that remains approximately independent of the number of controlled channels $N$. In contrast, for local modulation, where individual channels are modulated sequentially, the differential-intensity magnitude decreases as $1/\sqrt{N}$. As a result, global modulation maintains a comparatively high differential-intensity signal-to-noise ratio (SNR) as $N$ increases, whereas local modulation becomes progressively more susceptible to noise-induced binary decision errors. We further show that global modulation alone does not fully determine noise robustness: the structure of the modulation basis governs how effectively the differential-intensity SNR is preserved. We develop an analytical framework that connects the differential-intensity statistics and resulting decision errors to the achievable enhancement factor. Theoretical analysis and numerical simulations reveal the SNR-preservation advantage of an orthogonal Hadamard basis over a non-orthogonal random basis, while experiments show a more modest performance separation. Unlike random modulation, Hadamard modulation also avoids the need to optimize a regularization parameter. Our results identify global modulation and orthogonality as complementary mechanisms underlying noise robustness and provide a general principle for designing binary wavefront-shaping methods under noisy measurement conditions.
\end{abstract}

\setboolean{displaycopyright}{false} % Do not include copyright or licensing information in submission.

\begin{document}

\makeatletter
\providecommand{\@doi}{}
\makeatother
\maketitle

\section{Introduction}

Wavefront shaping enables coherent control of light transport through strongly scattering media, including biological tissue and other seemingly opaque disordered materials. By manipulating the incident optical field, multiply scattered waves can be made to interfere constructively at a selected output position~\cite{vellekoop2007focusing,vellekoop2008phase,popoff2010measuring,popoff2011controlling,mosk2012controlling,vellekoop2015feedback,rotter2017light,cao2022shaping,gigan2022roadmap}. The ability to concentrate light through such complex environments is central to applications ranging from biomedical imaging and optical manipulation to sensing and communications through disordered media~\cite{mosk2012controlling, yu2015recent, horstmeyer2015guidestar, gigan2022roadmap}. A widely used measure of this control is the enhancement factor $\eta$, defined as the ratio of the optimized target intensity to its ensemble-averaged reference intensity~\cite{vellekoop2007focusing,vellekoop2008phase,akbulut2011focusing,yilmaz2013optimal,vellekoop2015feedback,amitonova2016high,yu2017ultrahigh,nam2020increasing,woo2022optimal,mastiani2021noise,mastiani2024practical}. Beyond serving as a practical measure of wavefront-shaping performance, however, the enhancement factor is also a physically meaningful observable of the underlying scattering system~\cite{hsu2017correlation}. Optimal focusing is linked to the extreme-eigenvalue statistics of an effective transmission operator, and the fluctuations and distribution of the enhancement factor can therefore reveal long-range mesoscopic correlations and other statistical properties of wave transport~\cite{schehr2026largest}. Quantitative comparison with theory requires experimental wavefront-shaping schemes that can approach the predicted limits of their enhancement factors without being constrained by noise-induced errors in the optimized incident wavefront~\cite{ammar2025upper}.

\begin{figure}[ht!]
\centering
\includegraphics[width=\linewidth]{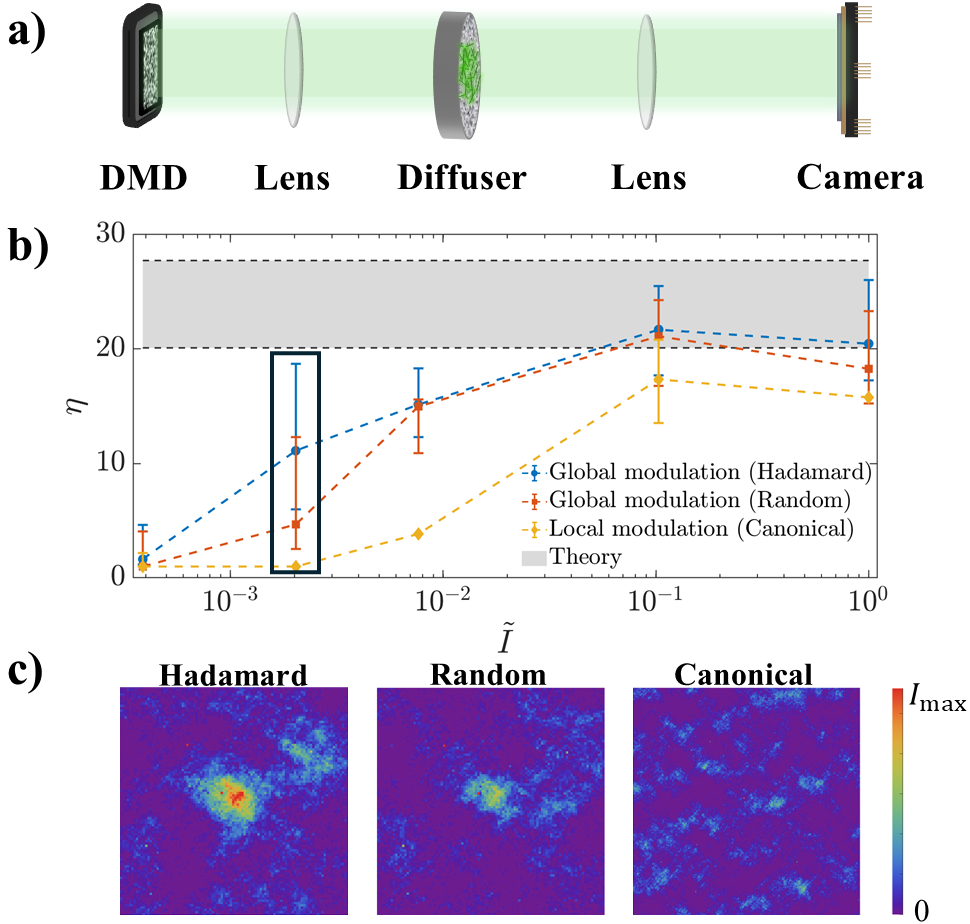}
\caption{(a) Simplified experimental setup for binary-amplitude modulation using a DMD. (b) Experimental enhancement factor $\eta$ as a function of the normalized photon budget $\tilde{I}$ for $N=128$. The gray shaded region indicates the range over which no binary decision errors are observed, with its finite width arising from fluctuations in the number of ON input segments $N'$. The black box indicates the photon-budget condition used for the example intensity patterns in (c). (c) Experimental focused intensity patterns at the photon budget indicated in (b) for global modulation using Hadamard and random bases and local canonical modulation.}
\label{fig:exp_setup}
\end{figure}

Among the different approaches to wavefront control, binary-amplitude modulation using digital micromirror devices (DMDs) is particularly attractive because of its simplicity and high modulation speed~\cite{akbulut2011focusing,conkey2012high,caravaca2013real,goorden2014superpixel,tao2015high,wang2015focusing,turtaev2017comparison,hoffmann2018kilohertz,geng2019high,nam2020increasing,zhao2021high,yang2021anti,ayoub2021high, gutierrez2024binary, yu2024high, guo2025rapid}. Each controlled DMD segment is assigned to one of two amplitude states, ON or OFF, determining whether its contribution is included in the modulated optical field. It has been employed for focusing through scattering media and multimode fibers~\cite{akbulut2011focusing,yu2017ultrahigh,geng2019high,nam2020increasing,yang2021anti,zhao2021focusing,liu2021high,gomes2022near,samanta2023controlling,shibukawa2024large,guo2025rapid}, transmission-matrix measurement~\cite{dremeau2015reference}, transmission-eigenchannel control~\cite{kim2014implementing}, structured-field projection through scattering media~\cite{yu2023ultrahigh, meng2026large}, ultrafast pulse and beam shaping~\cite{gu2015digital, cheng2015high}, optical manipulation~\cite{gauthier2016direct}, quantitative phase imaging~\cite{hu2020quantitative, zheng2017digital}, hyperspectral imaging~\cite{yi2020hadamard}, polarization control~\cite{mitchell2016high, zhao2019vector, wang2025compact, wei2026millisecond}, and non-Rayleigh speckle generation~\cite{chen2024high}. In the absence of measurement noise, the enhancement factor obtained with binary-amplitude modulation increases approximately linearly with the number of controlled input channels. For $N'$ input segments in the ON state, the ideal enhancement factor is $\eta = 1+(N'-1)/\pi$~\cite{akbulut2011focusing}. For a large number of statistically equivalent input segments, approximately half are selected in the ON state, such that $N'\approx N/2$ for $N\gg1$. In experiments, however, wavefront optimization relies on optical measurements with a finite signal-to-noise ratio (SNR), and measurement noise can degrade the fidelity of the optimized input field and reduce the achievable enhancement factor~\cite{vellekoop2008phase,yilmaz2013optimal,jang2017optical,mastiani2021noise,scheidt2022comparison,mouthaan2022effects,mastiani2024practical,ammar2025upper}. In binary-amplitude modulation, this degradation arises from incorrect decisions of the binary input states. Importantly, different modulation schemes can exhibit markedly different sensitivities to the same measurement noise~\cite{scheidt2022comparison,mouthaan2022effects,wang2025coded}. Hadamard modulation provides an instructive example: in binary-amplitude DMD systems, its SNR advantage depends on the underlying noise statistics~\cite{xu2017snr}, whereas in phase-only wavefront shaping the advantage arises from interference with an unmodulated reference field of comparable intensity~\cite{mastiani2021noise, ammar2025upper}. However, our understanding of the physical mechanisms governing noise robustness in binary-amplitude wavefront shaping remains incomplete. This understanding is essential not only for maximizing wavefront-shaping performance but also for reliably measuring the enhancement factor as a physical observable.

A key distinction lies in how the input channels (or equivalently, input segments) are modulated to probe the optical response. In local modulation, individual input segments are changed sequentially, so each binary-amplitude decision is based on the intensity perturbation produced by a single controlled segment. In global modulation, many input segments are changed simultaneously, and the state of each segment is decided from measurements involving collective changes of the incident wavefront. Although both approaches can reach essentially the same enhancement factor in the noise-free limit, their differential-intensity magnitudes scale fundamentally differently with the number of controlled segments. For fixed total incident power, the field contribution of an individual channel scales as $1/\sqrt{N}$. Consequently, the characteristic differential-intensity magnitude decreases as $1/\sqrt{N}$ for local modulation, whereas it remains independent of $N$ for global modulation. Global modulation therefore prevents the progressive loss of differential-intensity SNR that limits local modulation as the number of controlled channels increases.

Global modulation alone, however, does not fully determine noise robustness. The structure of the global modulation basis also determines how effectively the differential-intensity SNR is preserved when the measured differential-intensity values are mapped back to the individual input channels. A non-orthogonal random basis retains the $N$-independent differential-intensity magnitude of global modulation, but the inversion required to recover the input-channel contributions introduces signal mixing and attenuation, resulting in less efficient preservation of the effective differential-intensity SNR. An orthogonal Hadamard basis, in contrast, combines the large differential-intensity magnitude provided by global modulation with efficient preservation of the differential-intensity SNR under the basis transformation. Unlike random modulation, which requires regularized inversion and an appropriate choice of the regularization strength $\lambda$, Hadamard modulation provides a direct, parameter-free transformation between the measurement and input-segment bases. Indeed, normalized Hadamard bases constitute the only class of complete real orthonormal modulation bases with equal-magnitude binary entries~\cite{Williamson1947, Hedayat1978}. Hadamard modulation is therefore uniquely suited for noise-robust binary wavefront control, as it combines the complementary advantages of global modulation and orthogonality.

Here, we establish these two mechanisms as the physical origins of noise robustness in binary-amplitude wavefront shaping. We develop an analytical framework that connects the differential-intensity statistics to binary decision errors and, ultimately, to the achievable enhancement factor. Numerical simulations demonstrate that local canonical modulation becomes progressively noise-limited with increasing $N$, whereas global modulation retains its robustness. Within global modulation, the performance of a non-orthogonal random basis depends on the choice of a noise-dependent regularization strength $\lambda$, whereas an orthogonal Hadamard basis requires no such parameter selection. Experiments confirm the contrasting behavior of local and global modulation, although the separation between the two global schemes is more modest. Our results establish global orthogonal modulation as a physically motivated approach to noise-robust binary-amplitude wavefront shaping and provide a general design principle for selecting modulation schemes based on the differential-intensity statistics that fundamentally determine their noise robustness.

\section{Global and Local Modulation}
\label{sec:global_local}

\begin{figure*}[ht!]
\centering
\includegraphics[width=17.5 cm]{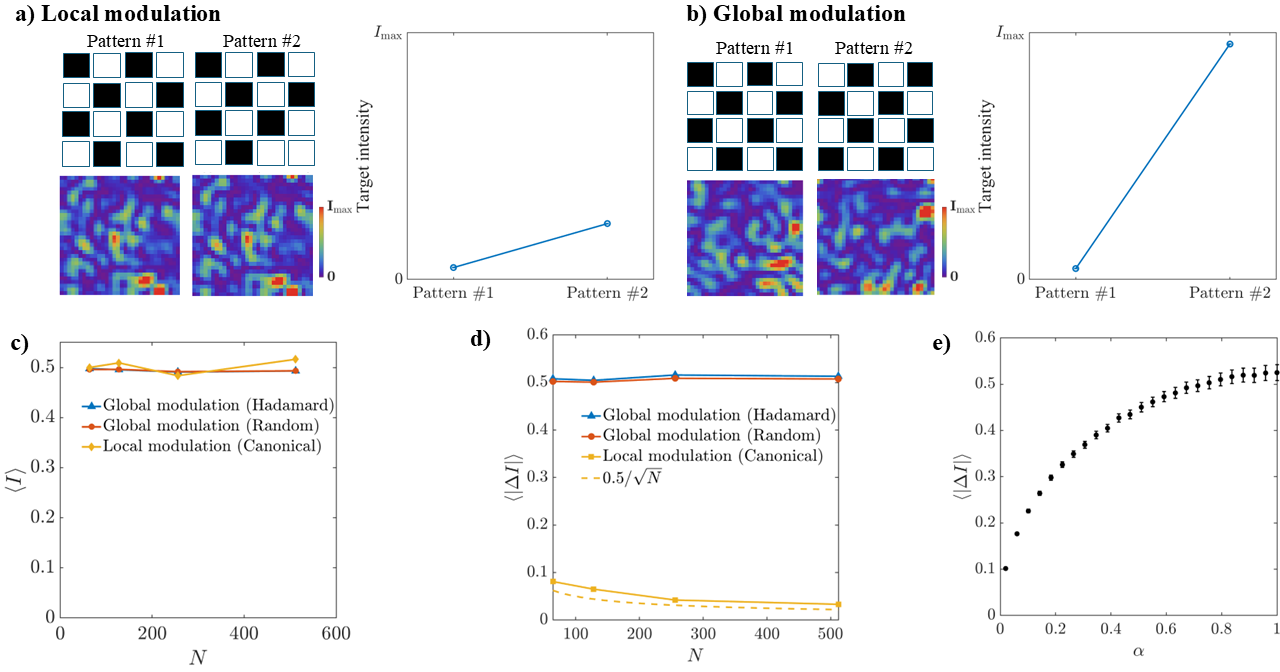}
\caption{Illustration of local and global modulation. (a) In local canonical modulation, the two input patterns differ in the state of a single input segment. (b) In global modulation, the two input patterns differ in the states of all $N$ input segments. The corresponding output speckle patterns are shown below each input pattern. (c) Numerical mean target intensity, $\langle I\rangle$, as a function of the number of controlled input segments $N$ for global modulation using Hadamard and random bases and local canonical modulation. (d) Numerical mean absolute differential intensity, $\langle|\Delta I|\rangle$, as a function of $N$. The orange dashed line indicates the expected $N^{-1/2}$ scaling for local canonical modulation, using
$\langle|\Delta I|\rangle=0.5/\sqrt{N}$. (e) Numerical mean absolute differential intensity as a function of the segment modulation ratio $\alpha$, showing the increase and eventual saturation of the differential intensity as the corresponding output speckle patterns become uncorrelated. Error bars indicate the variation of $\langle|\Delta I|\rangle$ over the evaluated realizations.}
\label{fig:global_local_cartoon}
\end{figure*}

In DMD-based binary-amplitude modulation, focusing can be achieved using two broad modulation schemes: global modulation \cite{conkey2012high,tao2015high,yu2017ultrahigh, liu2021high,kim2014implementing} and local modulation \cite{akbulut2011focusing,zhao2021focusing}. The distinction lies in how the optical response is interrogated during the optimization and, consequently, how the binary state of each DMD segment is determined. The specific Hadamard, random, and canonical modulation procedures used in this work are detailed in Sec.~6\ref{sec:modulation_procedures}.

Fig.~\ref{fig:exp_setup} provides an overview of the experimental setup used throughout this work. A more detailed schematic of the experimental setup is presented in Fig.~\ref{fig:detailed_setup}. A DMD placed in the Fourier plane of the front surface of the diffuser modulates the incident field, and a camera placed in the Fourier plane of the back surface records the speckle intensity in transmission. Further details of the optical setup are provided in Sec.~6\ref{sec:experimental_setup}. Using this setup, we first examine how the available photon budget affects the achievable enhancement factor for global modulation with Hadamard and random bases, as well as for local canonical modulation.

The experimental results in Fig.~\ref{fig:exp_setup}b reveal two distinct separations as the photon budget is reduced at a fixed number of input channels ($N = 128$). First, global modulation using Hadamard and random bases maintains a higher enhancement factor than local canonical modulation, which saturates at a systematically lower value. Second, within global modulation, the Hadamard basis remains comparatively robust, whereas the random basis degrades more rapidly. The global--local separation can be understood from a differential-intensity-SNR perspective: global modulation uses complementary patterns in which all $N$ input segments are modulated simultaneously, producing a comparatively large differential intensity at the target camera pixel. In contrast, local modulation relies on the much smaller intensity change produced by modulating a single input segment, or a small fraction of the input segments. The distinction between the two global bases, however, cannot be explained by the differential-intensity magnitude alone and, as we show below, arises from the way the basis structure affects the effective differential-intensity SNR.

\begin{figure}[ht!]
\centering
\includegraphics[width=\linewidth]{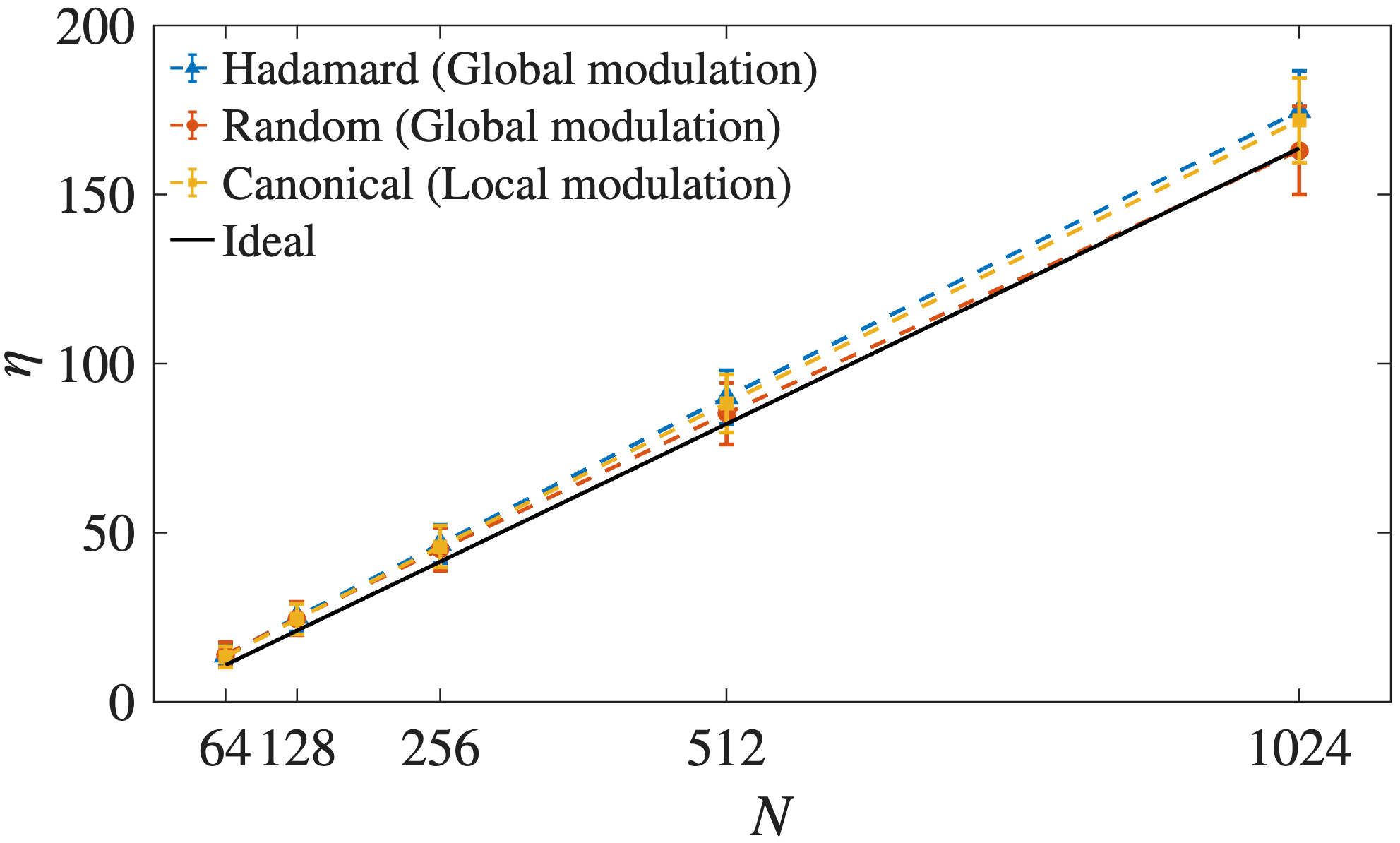}
\caption{Numerical enhancement factor $\eta$ as a function of the total number of controlled input segments $N$ under noise-free conditions. All three modulation schemes yield similar enhancement factors, in good agreement with the theoretical prediction.}
\label{fig:noiseless}
\end{figure}

Fig.~\ref{fig:global_local_cartoon} illustrates this distinction schematically in panels (a)--(b) and presents numerical simulation results for the target intensity and the decision-relevant differential intensity for the three modulation schemes in panels (c)--(e). In global modulation, complementary measurements produce differential intensities $\Delta I=I_2-I_1$ that are systematically larger than the intensity changes produced by local modulation, as illustrated schematically in Figs.~\ref{fig:global_local_cartoon}a and~\ref{fig:global_local_cartoon}b and quantified by the mean absolute differential intensity $\langle\lvert\Delta I\rvert\rangle$ in Fig.~\ref{fig:global_local_cartoon}d. Meanwhile, the mean target intensity $\langle I\rangle$ remains comparable across the three schemes over the explored range of $N$, as shown in Fig.~\ref{fig:global_local_cartoon}c, indicating that differences in the overall intensity level cannot account for the observed separation. Since the reliability of each binary decision is governed by the SNR of $\Delta I$ relative to the measurement fluctuations, the larger $\langle\lvert\Delta I\rvert\rangle$ produced by global modulation leads to a higher differential-intensity SNR and, consequently, more reliable binary decisions in the photon-limited regime. This measurement-level difference explains the separation between global and local modulation observed in Fig.~\ref{fig:exp_setup}b.

The magnitude of the differential intensity depends on the fraction of input segments that are modulated between consecutive patterns. Let $\alpha$ denote this segment modulation ratio, where $\alpha=1$ corresponds to modulation of all $N$ input segments and $\alpha\ll1$ approaches the local-modulation regime. Fig.~\ref{fig:global_local_cartoon}e shows the mean absolute differential intensity $\langle|\Delta I|\rangle$ as a function of $\alpha$. The differential-intensity magnitude increases with $\alpha$ and saturates as the corresponding output speckle patterns become uncorrelated.

To understand the difference in differential-intensity scaling, consider a fixed total input power distributed over $N$ controlled input segments. The field amplitude associated with a single input segment then scales as $1/\sqrt{N}$. In local canonical modulation, where only one segment is modulated at a time, the resulting field perturbation at the target camera pixel therefore scales as $1/\sqrt{N}$. The differential intensity is dominated by the interference between the existing field at the target camera pixel and this small perturbation, and consequently exhibits the same $1/\sqrt{N}$ scaling. In global modulation, by contrast, all $N$ input segments are modulated simultaneously. The resulting field perturbation is therefore a statistical sum of $N$ randomly phased contributions, each scaling as $1/\sqrt{N}$. Consequently, the characteristic magnitude of their combined field is independent of $N$. The characteristic differential-intensity magnitude for global modulation is therefore independent of $N$, whereas that for local canonical modulation scales as $1/\sqrt{N}$. Consequently, the ratio of the differential-intensity magnitudes for global and local canonical modulation scales as $\sqrt{N}$. A detailed derivation of these scaling relations is provided in Sec.~6\ref{sec:analytical_derivations}.

The scaling of the differential-intensity magnitude alone, however, cannot explain the differences in noise robustness between Hadamard and random modulation, since both are global modulation schemes that produce comparable differential-intensity magnitudes. The separation observed in Fig.~\ref{fig:exp_setup}b could, in principle, originate from different intrinsic performance limits rather than from different sensitivities to noise. To establish a noise-free baseline for the three modulation schemes, we perform numerical simulations in the absence of measurement noise. As shown in Fig.~\ref{fig:noiseless}, all three modulation schemes yield enhancement factors $\eta$ that agree within the error bars and are consistent with the analytical prediction. In particular, Hadamard and canonical modulation exhibit slightly higher enhancement factors than the ideal prediction calculated with $N'=N/2$. This difference is consistent with their slightly larger mean numbers of ON input channels, $\langle N'\rangle>N/2$, rather than different intrinsic noise-free enhancement factor limits. The corresponding mean and standard deviation of $N'$ for all three modulation schemes under noise-free conditions are presented in Figs.~\ref{fig:mean_Nprime_num} and~\ref{fig:std_Nprime_num}. The three modulation schemes therefore remain consistent with the same theoretical enhancement-factor scaling when their respective numbers of ON input channels are considered. The substantially larger experimental separations observed in Fig.~\ref{fig:exp_setup}b cannot be explained by these small noise-free differences alone and instead reveal the importance of measurement noise in determining the effective differential-intensity SNR and, consequently, the reliability of binary decisions. The difference between Hadamard and random modulation further highlights the importance of the choice of global modulation basis in preserving the differential-intensity SNR.

\section{Noise-Induced Decision Errors and Enhancement Factor}

Binary-amplitude wavefront shaping relies on a sequence of binary decisions inferred from measured intensity differences. For each decision, the sign of the measured differential intensity $\widetilde{\Delta I}$ determines the preferred modulation state. In the presence of measurement noise, however, the sign of $\widetilde{\Delta I}$ can be reversed relative to its noise-free value, leading to an incorrect binary decision. Such noise-induced decision errors reduce constructive interference at the target camera pixel and, consequently, lower the achievable enhancement factor.

\begin{figure*}[ht!]
\centering
\includegraphics[width=16 cm]{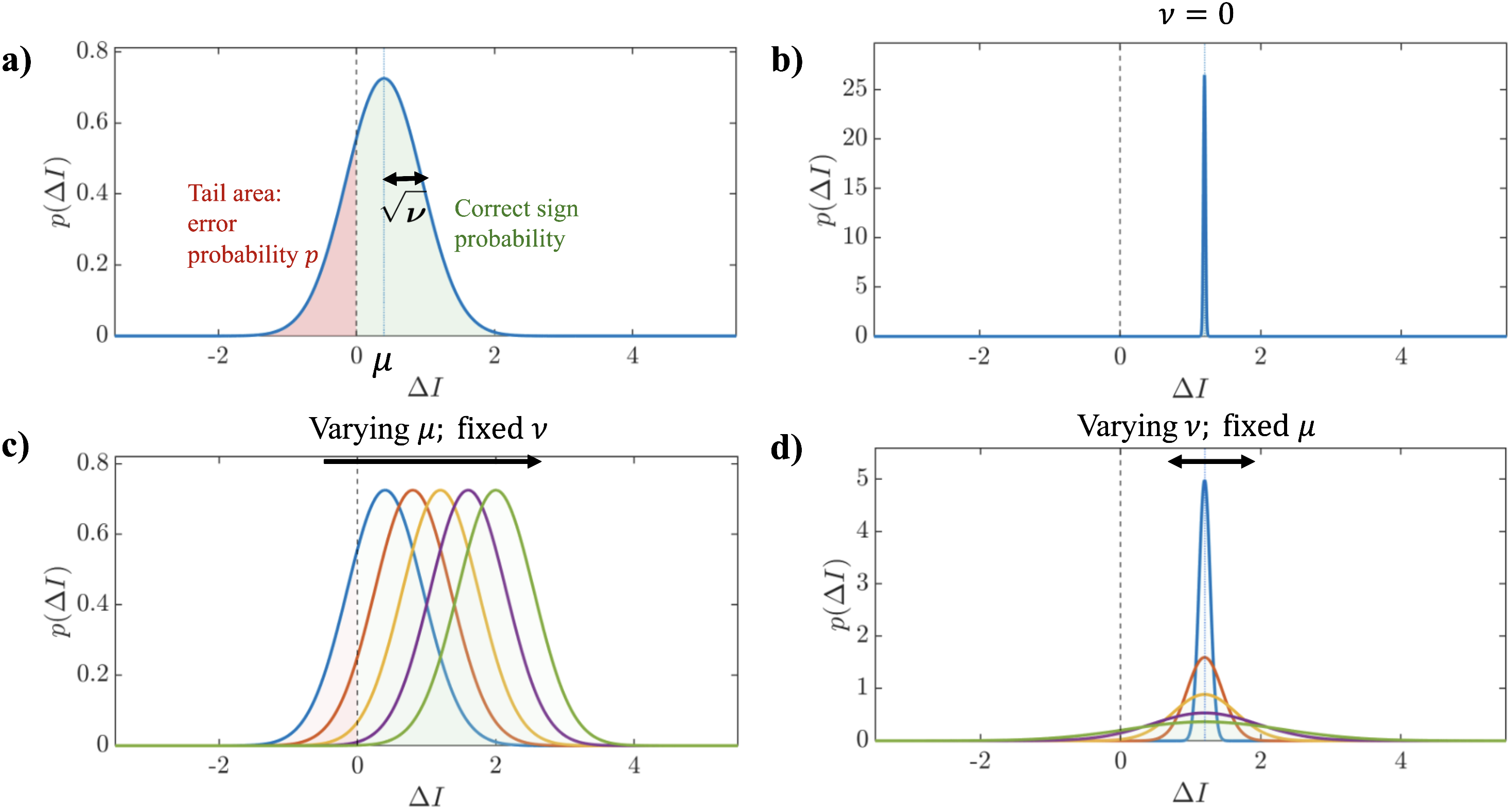}
\caption{Statistical description of noise-induced binary decision errors. (a) Gaussian distribution of the measured differential intensity $\widetilde{\Delta I}$ with mean $\mu$ and variance $\nu$. The dashed line at $\widetilde{\Delta I}=0$ denotes the decision boundary, and the wrong-sign region defines the decision-error probability $p$. (b) In the noise-free limit, $\nu\rightarrow0$, the decision becomes deterministic. (c) Increasing $|\mu|$ at fixed $\nu$ reduces the error probability. (d) Increasing $\nu$ at fixed $\mu$ increases the error probability.}
\label{fig:anaytical_model_cartoon}
\end{figure*}

We therefore describe each binary decision statistically in terms of the measured differential intensity $\widetilde{\Delta I}$. Assuming Gaussian measurement noise, we write
\begin{equation}
\widetilde{\Delta I} \sim \mathcal{N}(\mu,\nu),
\end{equation}
where $\mu$ is the noise-free differential intensity and $\nu$ is the measurement-noise variance. As illustrated in Fig.~\ref{fig:anaytical_model_cartoon}, the reliability of the binary decision is determined by the separation of the distribution from the decision threshold relative to its width. Increasing $|\mu|$ or decreasing $\nu$ reduces the probability that noise reverses the sign of $\widetilde{\Delta I}$. In the noise-free limit, $\nu\rightarrow0$, the distribution collapses to its noise-free value and the binary decision becomes deterministic.

The differential intensity used for each binary decision is defined as
\begin{equation}
\Delta I = I_2-I_1,
\label{eq:deltaI}
\end{equation}
where the definitions of $I_1$ and $I_2$ depend on the modulation scheme. For global modulation using Hadamard or random bases, $I_1$ and $I_2$ are the target intensities measured for two complementary DMD patterns. For local canonical modulation, they correspond to the target intensities measured before and after modulating a single input segment.

The reliability of a binary decision is determined by the magnitude of the noise-free differential intensity relative to the measurement fluctuations. We therefore define the differential-intensity signal-to-noise ratio as
\begin{equation}
\mathrm{SNR}
=
\frac{|\mu|}{\sqrt{\nu}},
\label{eq:decision_snr}
\end{equation}
where $\mu$ and $\nu$ are the mean and variance of the measured differential intensity $\widetilde{\Delta I}$, respectively. A larger differential-intensity SNR reduces the probability of a noise-induced sign error and hence of an incorrect binary decision.

For global modulation, the measured differential intensities are defined in the modulation-basis domain rather than in the domain of individual input segments. We denote the modulation-basis index by $n'$, such that $\widetilde{\Delta I}_{n'}$ represents the noisy differential intensity associated with the $ n'$-th global modulation pattern. To determine the preferred binary state of each input segment, these measurements must be transformed back to the input-segment basis,
\begin{equation}
\widetilde{\Delta I}_{n'}
\quad \longrightarrow \quad
\widetilde{\Delta I}_{n},
\end{equation}
where $n$ indexes the individual input segments. As we show below, the structure of this transformation determines how the differential-intensity SNR is preserved, providing the key distinction between Hadamard and random global modulation.

We model measurement noise directly in the differential-intensity domain. For each global modulation pattern, the measured differential intensity is written as
\begin{equation}
\widetilde{\Delta I}_{n'}
=
\Delta I_{n'}
+
\epsilon_{n'},
\end{equation}
where $\Delta I_{n'}$ is the noise-free differential intensity and $\epsilon_{n'}$ represents the measurement noise. We assume that the measurement noise is independent across modulation patterns and has the same variance for all patterns,
\begin{equation}
\mathrm{Var}\!\left(\epsilon_{n'}\right)
=
\sigma_{\Delta}^{2}.
\end{equation}
Within this effective-noise description, our analysis is restricted to additive, intensity-independent measurement noise, such as detector readout noise, represented by the differential-intensity noise level $\sigma_{\Delta}$. For intensity-dependent noise sources, such as shot noise or laser excess noise, the SNR scaling may differ and can modify the relative noise robustness of the modulation schemes considered here; nevertheless, the framework can be extended to such cases by incorporating the corresponding noise statistics.

\subsection{Hadamard Modulation: SNR Preservation by Orthogonality}

For global modulation using a Hadamard basis, the measured differential intensities are transformed from the modulation-basis domain to the input-segment basis using an orthonormal Hadamard matrix $H$, satisfying
\begin{equation}
H^{\mathsf T}H=I.
\end{equation}
Here, $H_{n'n}$ specifies the contribution of input segment $n$ to Hadamard modulation pattern $n'$. The noisy differential intensity associated with input segment $n$ is then obtained as
\begin{equation}
\widetilde{\Delta I}_{n}^{\mathrm{(H)}}
=
\sum_{n'=1}^{N}
\widetilde{\Delta I}_{n'}^{\mathrm{(H)}}H_{n'n}.
\label{eq:hadamard_basis_transform}
\end{equation}

Because the measurement noise has a zero mean, the mean transformed differential intensity is
\begin{equation}
\mu_n^{(H)}
=
\sum_{n'=1}^{N}
\Delta I_{n'}^{(H)}H_{n'n},
\end{equation}
where
$\Delta I_{n'}^{(H)}
=
\langle\widetilde{\Delta I}_{n'}^{(H)}\rangle$
is the corresponding noise-free differential intensity.

The key consequence of the Hadamard basis is that its orthogonality preserves the noise covariance under this transformation. For independent measurement noise with equal variance $\sigma_{\Delta}^{2}$ across the Hadamard modulation patterns, the covariance in the modulation-basis domain is $\sigma_{\Delta}^{2}I$. The transformed covariance is therefore
\begin{equation}
H^{\mathsf T}
\left(\sigma_{\Delta}^{2}I\right)
H
=
\sigma_{\Delta}^{2}I,
\end{equation}
so that every input-segment decision retains the same noise variance,
\begin{equation}
\nu_n^{(H)}
=
\sigma_{\Delta}^{2}.
\label{eq:hadamard_variance}
\end{equation}
Thus, the orthogonal Hadamard transformation introduces neither noise amplification nor inter-segment noise correlations, allowing the differential-intensity SNR provided by global modulation to be efficiently preserved in the input-segment basis.

\subsection{Random Modulation: Effect of Non-Orthogonality on Differential-Intensity SNR}

For global modulation using a random basis, the measured differential intensities must similarly be transformed from the modulation-basis domain to the input-segment basis. Unlike the Hadamard matrix, however, the random modulation matrix $R$ is not orthogonal. We therefore perform the transformation using ridge regularization,
\begin{equation}
\widetilde{\Delta I}_{n}^{\mathrm{(R)}}
=
\sum_{n'=1}^{N}
\widetilde{\Delta I}_{n'}^{\mathrm{(R)}}
\left[
R
\left(
R^{\mathsf T}R+\lambda I
\right)^{-1}
\right]_{n'n},
\label{eq:random_basis_transform}
\end{equation}
where $R_{n'n}$ specifies the contribution of input segment $n$ to random modulation pattern $n'$, and $\lambda$ is the ridge-regularization strength. For the numerical and experimental results presented in the main text, we use $\lambda=0.05$. The dependence of the
enhancement factor on the regularization strength is examined
in Sec.~6\ref{sec:regularization}. The regularization strength $\lambda$ introduces a trade-off between reconstruction fidelity and noise sensitivity. The optimal choice of $\lambda$ therefore depends on the measurement-noise level, as shown in Fig.~\ref{fig:lambda_enhancement_diff_sigma}. In contrast, the orthogonal Hadamard transformation requires no regularization parameter.

The non-orthogonality of the random basis has two consequences for the differential-intensity SNR. First, the transformed mean differential intensity,
\begin{equation}
\mu_{n}^{\mathrm{(R)}}
=
\left\langle
\widetilde{\Delta I}_{n}^{\mathrm{(R)}}
\right\rangle,
\end{equation}
is generally a mixed and attenuated representation of the ideal input-segment differential intensity. Neglecting inter-segment mixing, this attenuation can be expressed approximately as
\begin{equation}
\mu_{n}^{\mathrm{(R)}}
\approx
g_n \Delta I_n,
\end{equation}
where $g_n$ is an effective signal-recovery factor for input segment $n$.

Second, the measurement-noise covariance is generally not preserved by the non-orthogonal transformation. For independent measurement noise with variance $\sigma_{\Delta}^{2}$ in the modulation-basis domain, the noise variance associated with input segment $n$ after reconstruction is
\begin{equation}
\nu_{n}^{\mathrm{(R)}}
=
\sigma_{\Delta}^{2}
\left[
\left(
R^{\mathsf T}R+\lambda I
\right)^{-1}
R^{\mathsf T}R
\left(
R^{\mathsf T}R+\lambda I
\right)^{-1}
\right]_{nn}.
\end{equation}
Unlike the Hadamard case, $\nu_{n}^{\mathrm{(R)}}$ is generally segment-dependent, reflecting the non-orthogonality of the random modulation basis and the regularized inversion required to recover the input-segment differential intensities.

Together, signal mixing and attenuation, along with the modified noise variance, alter the effective differential-intensity SNR,
\begin{equation}
\mathrm{SNR}_{n}^{(\mathrm{R})}
=
\frac{|\mu_{n}^{(\mathrm{R})}|}
{\sqrt{\nu_{n}^{(\mathrm{R})}}},
\end{equation}
relative to the orthogonal Hadamard case. Thus, although random modulation retains the $N$-independent differential-intensity magnitude of global modulation, non-orthogonality prevents this advantage from being transferred to the input-segment decisions as efficiently as in the Hadamard basis.

\subsection{Local Canonical Modulation: Differential Intensity Scaling}

For local canonical modulation, no basis transformation is required because each differential measurement directly probes the response of a single input segment. The differential intensity associated with input segment $n$ is therefore
\begin{equation}
\Delta I_n^{\mathrm{(C)}}
=
I_n^{\mathrm{(2)}}-I_n^{\mathrm{(1)}},
\label{eq:canonical_deltaI}
\end{equation}
where $I_n^{\mathrm{(1)}}$ and $I_n^{\mathrm{(2)}}$ are the noise-free target intensities before and after modulating input segment $n$.

For zero-mean measurement noise, the mean noisy differential intensity is
\begin{equation}
\mu_n^{\mathrm{(C)}}
=
\left\langle
\widetilde{\Delta I}_n^{\mathrm{(C)}}
\right\rangle
=
\Delta I_n^{\mathrm{(C)}},
\end{equation}
with variance
\begin{equation}
\nu_n^{\mathrm{(C)}}
=
\mathrm{Var}
\left(
\widetilde{\Delta I}_n^{\mathrm{(C)}}
\right).
\end{equation}
The corresponding differential-intensity SNR is therefore
\begin{equation}
\mathrm{SNR}_n^{(\mathrm{C})}
=
\frac{|\Delta I_n^{(\mathrm{C})}|}
{\sqrt{\nu_n^{(\mathrm{C})}}}.
\end{equation}

Unlike global modulation, the limitation of local canonical modulation does not arise from a basis transformation. Instead, it originates directly from the scaling of the differential-intensity magnitude. As established in Sec.~\ref{sec:global_local}, for fixed total input power, the characteristic magnitude of the local differential intensity scales as $1/\sqrt{N}$. Consequently, for a comparable measurement-noise level, the differential-intensity SNR decreases with increasing $N$, making local canonical modulation progressively more susceptible to noise-induced binary decision errors.

\subsection{From Differential-Intensity SNR to Decision Reliability}

For each input segment $n$, the differential-intensity SNR is determined by the corresponding mean $\mu_n$ and variance $\nu_n$,
\begin{equation}
\mathrm{SNR}_n
=
\frac{|\mu_n|}{\sqrt{\nu_n}}.
\end{equation}
A noise-induced binary decision error occurs when the sign of the measured differential intensity differs from that of its mean. Assuming Gaussian measurement noise, the corresponding error probability is
\begin{equation}
p_n
=
\Pr\left[
\mathrm{sign}\left(\widetilde{\Delta I}_n\right)
\neq
\mathrm{sign}\left(\mu_n\right)
\right]
=
Q\left(\mathrm{SNR}_n\right),
\label{eq:decision_error}
\end{equation}
where $Q(x)$ is the upper-tail probability of a standard normal variable.

\begin{figure}[ht!]
\centering
\includegraphics[width=\linewidth]{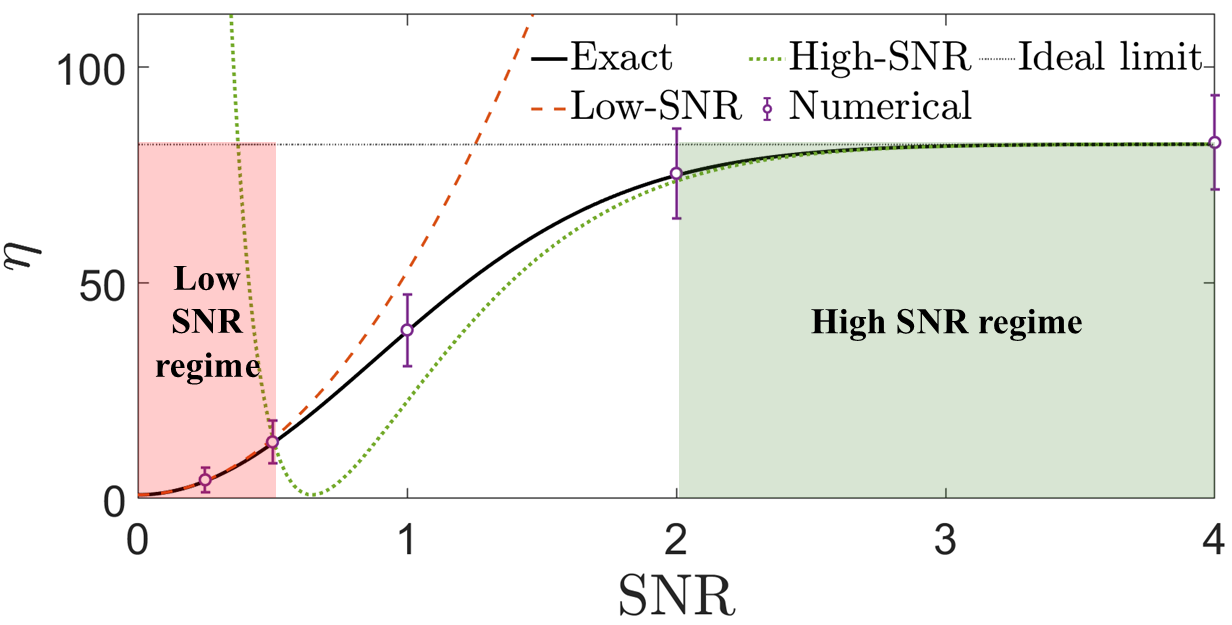}
\caption{Enhancement factor $\eta$ as a function of differential-intensity SNR for $N=512$. The exact analytical prediction is compared with the low- and high-SNR asymptotic approximations and numerical simulation results. The horizontal dotted line denotes the ideal noise-free enhancement factor, while the shaded regions indicate the low- and high-SNR regimes in which the corresponding asymptotic expressions apply. Error bars indicate the standard deviation of the enhancement factor across different realizations.}
\label{fig:high_low_SNR_cartoon}
\end{figure}

The Gaussian assumption provides a convenient closed-form relation between the differential-intensity SNR and the decision-error probability, but it is not essential to the framework. For non-Gaussian measurement statistics, the decision-error probability is not generally determined by the SNR alone and must instead be evaluated from the probability distribution of the measured differential intensity as the probability mass on the wrong side of the decision boundary. The decision-reliability framework itself, however, remains unchanged.

The corresponding decision reliability factor is defined as
\begin{equation}
r_n
=
1-2p_n.
\label{eq:decision_reliability}
\end{equation}
Thus, $r_n=1$ corresponds to an error-free binary decision, whereas $r_n=0$ corresponds to a random binary decision with equal probabilities of being correct or incorrect ($p_n=0.5$).

Because different input segments contribute unequally to the optimized target field, we weight their individual reliabilities according to the strength of their contributions. For global modulation using Hadamard or random bases, we define the effective decision reliability as
\begin{equation}
r^{\mathrm{(G)}}
=
\frac{
\sum_{n=1}^{N}
|\mu_n|\,r_n
}{
\sum_{n=1}^{N}
|\mu_n|
}.
\label{eq:r_weighted_global}
\end{equation}
Here, $|\mu_n|$ is the magnitude of the mean reconstructed differential intensity associated with input segment $n$.

For local canonical modulation, each differential measurement directly probes a single input segment. We therefore characterize the contribution of each input segment to the optimized field by the corresponding change in the target field amplitude,
\begin{equation}
\Delta A_n
=
\sqrt{I_n^{(2)}}
-
\sqrt{I_n^{(1)}},
\end{equation}
giving
\begin{equation}
r^{\mathrm{(C)}}
=
\frac{
\sum_{n=1}^{N}
|\Delta A_n|\,r_n
}{
\sum_{n=1}^{N}
|\Delta A_n|
}.
\label{eq:r_canonical}
\end{equation}
The use of $|\Delta A_n|$ rather than $|\Delta I_n|$ is motivated by the relation
\begin{equation}
I_n^{(2)}-I_n^{(1)}
=
\Delta A_n
\left(
\sqrt{I_n^{(2)}}+\sqrt{I_n^{(1)}}
\right),
\end{equation}
which shows that the differential intensity contains an additional factor that depends on the target field amplitudes before and after modulation.

\subsection{SNR Dependence of Decision Reliability and Enhancement Factor}

Under the Gaussian noise assumption, Eq.~(\ref{eq:decision_reliability}) gives the decision reliability directly in terms of the differential-intensity SNR as
\begin{equation}
r_n
=
1-2Q\left(\mathrm{SNR}_n\right)
=
\operatorname{erf}
\left(
\frac{\mathrm{SNR}_n}{\sqrt{2}}
\right).
\label{eq:r_exact}
\end{equation}
Equation~(\ref{eq:r_exact}) provides a direct connection between the differential-intensity SNR and the reliability of the corresponding binary decision. For $\mathrm{SNR}_n\rightarrow0$, the binary decision becomes random and $r_n\rightarrow0$, whereas for $\mathrm{SNR}_n\rightarrow\infty$, noise-induced sign errors vanish and $r_n\rightarrow1$.

In the low-SNR regime, $\mathrm{SNR}_n\ll1$, expansion of Eq.~(\ref{eq:r_exact}) gives
\begin{equation}
r_n
=
\sqrt{\frac{2}{\pi}}
\left[
\mathrm{SNR}_n
-
\frac{\mathrm{SNR}_n^3}{6}
+
\frac{\mathrm{SNR}_n^5}{40}
-\cdots
\right],
\end{equation}
and therefore, to leading order,
\begin{equation}
r_n
\approx
\sqrt{\frac{2}{\pi}}
\,\mathrm{SNR}_n.
\label{eq:r_low_SNR}
\end{equation}
Thus, when measurement fluctuations dominate over the magnitude of the mean differential intensity, the decision reliability increases linearly with the differential-intensity SNR.

For global modulation, the effective decision reliability in the low-SNR regime is therefore, to leading order,
\begin{equation}
r_{\mathrm{low}}^{\mathrm{(G)}}
=
\sqrt{\frac{2}{\pi}}
\left\langle
\mathrm{SNR}_n^{\mathrm{(G)}}
\right\rangle_n,
\label{eq:r_low_global}
\end{equation}
whereas for local canonical modulation,
\begin{equation}
r_{\mathrm{low}}^{\mathrm{(C)}}
=
\sqrt{\frac{2}{\pi}}
\left\langle
\mathrm{SNR}_n^{\mathrm{(C)}}
\right\rangle_n.
\label{eq:r_low_canonical}
\end{equation}
Here, $\langle\cdot\rangle_n$ denotes the corresponding weighted average over input segments, with the weights defined by Eqs.~(\ref{eq:r_weighted_global}) and~(\ref{eq:r_canonical}) for global and local canonical modulation, respectively.

As established in Sec.~\ref{sec:global_local}, the characteristic differential-intensity magnitude for global modulation is independent of $N$, whereas that for local canonical modulation scales as $1/\sqrt{N}$. For an $N$-independent measurement-noise level, the corresponding differential-intensity SNRs therefore scale as
\begin{equation}
\mathrm{SNR}^{\mathrm{(G)}}
\propto N^0,
\qquad
\mathrm{SNR}^{\mathrm{(C)}}
\propto N^{-1/2}.
\label{eq:snr_scaling}
\end{equation}
Consequently, in the low-SNR regime, the decision reliability of global modulation remains independent of $N$, whereas that of local canonical modulation decreases as $1/\sqrt{N}$.

In the high-SNR regime, $\mathrm{SNR}_n\gg1$, the decision-error probability under Gaussian measurement noise is exponentially small,
\begin{equation}
Q\left(\mathrm{SNR}_n\right)
\approx
\frac{1}{\sqrt{2\pi}}
\frac{
\exp\left(-\mathrm{SNR}_n^2/2\right)
}{
\mathrm{SNR}_n
}.
\end{equation}
Substitution into Eq.~(\ref{eq:decision_reliability}) gives
\begin{equation}
r_n
\approx
1-
\sqrt{\frac{2}{\pi}}
\frac{
\exp\left(-\mathrm{SNR}_n^2/2\right)
}{
\mathrm{SNR}_n
}.
\label{eq:r_high_SNR}
\end{equation}

\begin{figure}[ht!]
\centering
\includegraphics[width=\linewidth]{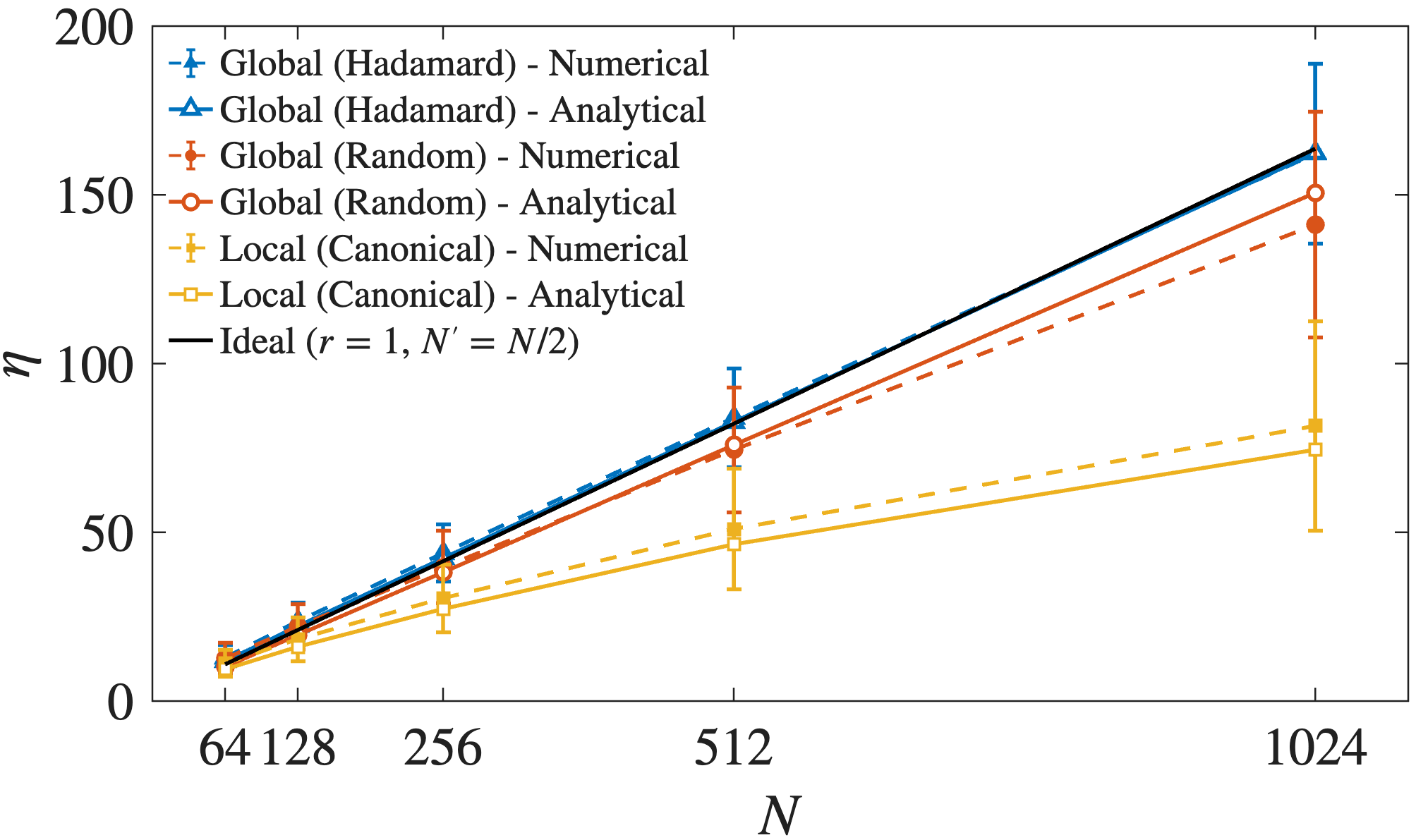}
\caption{Numerical results and analytical predictions for the enhancement factor at $\sigma=0.075$. The ensemble-averaged enhancement factor $\eta$ is shown as a function of the total number of controlled input segments $N$ for global Hadamard modulation, global random modulation, and local canonical modulation. Dashed curves with filled markers represent the numerical results, whereas solid curves with open markers show the corresponding analytical predictions. The solid black line represents the ideal noise-free enhancement factor calculated with $r=1$ and $N'=N/2$. Error bars indicate the standard deviation of the numerical enhancement factor across independent focusing realizations.}
\label{fig:numerical_noisy}
\end{figure}

For global modulation, the effective decision reliability in the high-SNR regime is therefore, to leading order,
\begin{equation}
r_{\mathrm{high}}^{\mathrm{(G)}}
=
1-
\sqrt{\frac{2}{\pi}}
\left\langle
\frac{
\exp\left[-\left(\mathrm{SNR}_n^{\mathrm{(G)}}\right)^2/2\right]
}{
\mathrm{SNR}_n^{\mathrm{(G)}}
}
\right\rangle_n,
\label{eq:r_high_global}
\end{equation}
whereas for local canonical modulation,
\begin{equation}
r_{\mathrm{high}}^{\mathrm{(C)}}
=
1-
\sqrt{\frac{2}{\pi}}
\left\langle
\frac{
\exp\left[-\left(\mathrm{SNR}_n^{\mathrm{(C)}}\right)^2/2\right]
}{
\mathrm{SNR}_n^{\mathrm{(C)}}
}
\right\rangle_n.
\label{eq:r_high_canonical}
\end{equation}
In both cases, the decision reliability approaches unity exponentially fast as the differential-intensity SNR increases. However, because the local canonical differential-intensity SNR scales as $N^{-1/2}$, increasing $N$ drives local canonical modulation away from the high-SNR regime, whereas global modulation can remain close to the noise-free limit.

The enhancement factor in the presence of measurement noise is expressed in terms of the effective decision reliability factor $r$ as
\begin{equation}
\eta
=
1+
r^2\frac{N'-1}{\pi},
\label{eq:eta_general}
\end{equation}
where $N'$ is the number of input segments in the ON state. Equation~(\ref{eq:eta_general}) recovers the ideal noise-free enhancement factor,
\begin{equation}
\eta_{\mathrm{ideal}}
=
1+\frac{N'-1}{\pi},
\label{eq:eta_ideal}
\end{equation}
for $r=1$, whereas $r\rightarrow0$ gives $\eta\rightarrow1$. A derivation of Eq.~(\ref{eq:eta_general}), including the physical origin of its quadratic dependence on $r$, is provided in Sec.~6\ref{sec:analytical_derivations}.

In the low-SNR regime, substituting Eqs.~(\ref{eq:r_low_global}) and~(\ref{eq:r_low_canonical}) into Eq.~(\ref{eq:eta_general}) gives, for global modulation,
\begin{equation}
\eta_{\mathrm{low}}^{\mathrm{(G)}}
=
1+
\frac{2(N'-1)}{\pi^2}
\left[
\left\langle
\mathrm{SNR}_n^{\mathrm{(G)}}
\right\rangle_n
\right]^2,
\label{eq:eta_low_global}
\end{equation}
and for local canonical modulation,
\begin{equation}
\eta_{\mathrm{low}}^{\mathrm{(C)}}
=
1+
\frac{2(N'-1)}{\pi^2}
\left[
\left\langle
\mathrm{SNR}_n^{\mathrm{(C)}}
\right\rangle_n
\right]^2.
\label{eq:eta_low_canonical}
\end{equation}
Thus, in the low-SNR regime, the excess enhancement $\eta-1$ scales quadratically with the effective differential-intensity SNR. Assuming $N'\propto N$ and using the SNR scaling relations in Eq.~(\ref{eq:snr_scaling}), we obtain
\begin{equation}
\eta_{\mathrm{low}}^{\mathrm{(G)}}-1\propto N,
\qquad
\eta_{\mathrm{low}}^{\mathrm{(C)}}-1\propto N^0.
\label{eq:eta_low_scaling}
\end{equation}
Consequently, global modulation retains the linear enhancement scaling with $N$, whereas the enhancement factor for local canonical modulation approaches an $N$-independent value.

In the high-SNR regime, substituting Eqs.~(\ref{eq:r_high_global}) and~(\ref{eq:r_high_canonical}) into Eq.~(\ref{eq:eta_general}) gives, for global modulation,
\begin{equation}
\eta_{\mathrm{high}}^{\mathrm{(G)}}
=
1+
\frac{N'-1}{\pi}
\left[
1-
\sqrt{\frac{2}{\pi}}
\left\langle
\frac{
\exp\left[-\left(\mathrm{SNR}_n^{\mathrm{(G)}}\right)^2/2\right]
}{
\mathrm{SNR}_n^{\mathrm{(G)}}
}
\right\rangle_n
\right]^2,
\label{eq:eta_high_global}
\end{equation}
whereas for local canonical modulation,
\begin{equation}
\eta_{\mathrm{high}}^{\mathrm{(C)}}
=
1+
\frac{N'-1}{\pi}
\left[
1-
\sqrt{\frac{2}{\pi}}
\left\langle
\frac{
\exp\left[-\left(\mathrm{SNR}_n^{\mathrm{(C)}}\right)^2/2\right]
}{
\mathrm{SNR}_n^{\mathrm{(C)}}
}
\right\rangle_n
\right]^2.
\label{eq:eta_high_canonical}
\end{equation}
At sufficiently high differential-intensity SNR, the decision-error probabilities become exponentially small, and both enhancement factors approach the ideal noise-free limit,
\begin{equation}
\eta^{\mathrm{(G,C)}}
\longrightarrow
1+\frac{N'-1}{\pi}.
\end{equation}

Figure~\ref{fig:high_low_SNR_cartoon} summarizes these regimes by comparing the exact analytical prediction with the low- and high-SNR approximations and numerical simulation results. The low-SNR approximation captures the quadratic increase of the enhancement factor with the effective differential-intensity SNR, whereas the high-SNR approximation describes its asymptotic approach to the ideal noise-free limit.

\section{Results}

\subsection{Numerical Results}

We first test the analytical framework using numerical simulations under controlled measurement-noise conditions. The complete numerical procedure is described in Sec.~6\ref{sec:numerical_model}. We present the ensemble-averaged enhancement factor as a function of the total number of controlled input segments $N$, since the number of segments in the ON state, $N'$, can vary across realizations. The corresponding mean and standard deviation of $N'$ under noise-free conditions are presented in Figs.~\ref{fig:mean_Nprime_num} and~\ref{fig:std_Nprime_num} in Sec.~6\ref{sec:N_prime_stats}.

\begin{figure}[ht!]
\centering
\includegraphics[width=\linewidth]{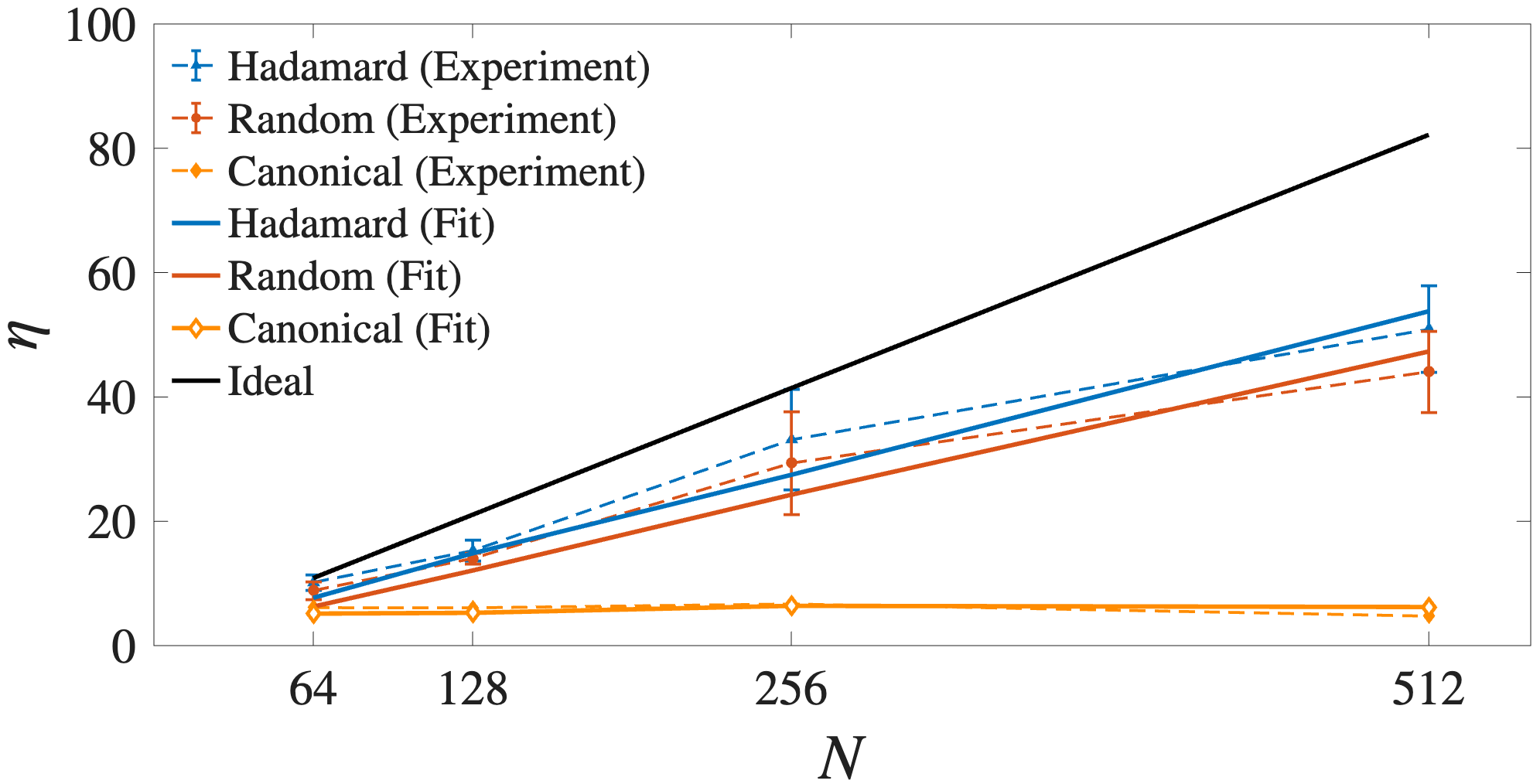}
\caption{Experimental enhancement factors and corresponding analytical fits as a function of the total number of controlled input segments $N$ for global Hadamard modulation, global random modulation, and local canonical modulation. Dashed curves with filled markers represent the experimental results, whereas solid curves with open markers show the corresponding analytical fits obtained using an effective SNR-scale parameter while keeping the remaining analytical framework unchanged. The solid black line represents the ideal noise-free enhancement factor calculated with $r=1$ and $N'=N/2$. Error bars indicate the standard deviation of the experimental enhancement factor across independent focusing realizations for the two global modulation schemes.}
\label{fig:exp_noisy}
\end{figure}

The numerical model provides the ideal noise-free intensity $I$ for each measurement, to which we add independent Gaussian measurement noise according to
\begin{equation}
\widetilde{I}=I+\sigma\xi,
\end{equation}
where $\xi$ is an independently generated standard normal random variable, $\xi\sim\mathcal{N}(0,1)$, and $\sigma$ determines the noise amplitude. The simulated measurement therefore fluctuates around the ideal intensity without introducing a systematic bias, such that $\langle\widetilde{I}\rangle=I$.

The noisy simulations were performed with $\sigma=0.075$, using a ridge-regularization parameter of $\lambda=0.05$ for random modulation.

Figure~\ref{fig:numerical_noisy} compares the numerical enhancement factors with the corresponding analytical predictions for $\sigma=0.075$. For both global modulation schemes, the enhancement factor increases approximately linearly with $N$. Under these noise and reconstruction conditions, Hadamard modulation yields higher enhancement factors than random modulation throughout the investigated range of $N$. Hadamard modulation closely follows the ideal noise-free enhancement factor calculated with $r=1$ and $N'=N/2$, whereas random modulation exhibits a reduced enhancement factor. For local canonical modulation, the enhancement factor also increases with $N$, but with a considerably smaller slope than for either global modulation scheme.

The distinct behaviors of global and local modulation reflect the scaling of the differential-intensity magnitude established in Sec.~\ref{sec:global_local}. For global modulation, the characteristic differential-intensity magnitude is independent of $N$. With an $N$-independent measurement-noise level, the corresponding differential-intensity SNR and decision reliability therefore remain approximately independent of $N$. The factor $r^2$ in Eq.~(\ref{eq:eta_general}) consequently reduces the slope of the enhancement factor as a function of $N$ without changing its approximately linear dependence on $N$.

For local canonical modulation, in contrast, the characteristic differential-intensity magnitude scales as $1/\sqrt{N}$, and the corresponding differential-intensity SNR therefore decreases with increasing $N$. At the present noise level, the enhancement factor for local canonical modulation still increases with $N$ over the investigated range, but remains considerably lower than that for global modulation. As predicted by Eq.~(\ref{eq:eta_low_scaling}), the enhancement factor for local canonical modulation approaches an $N$-independent value in the low-SNR regime. This asymptotic behavior is not observed within the investigated range of $N$ at $\sigma=0.075$.

The comparison between the two global modulation schemes tests the second mechanism identified in the analytical framework. Although both Hadamard and random modulation produce differential-intensity magnitudes independent of $N$, Hadamard modulation yields higher enhancement factors under the present noise and reconstruction conditions. This distinction arises from the transformation of the measured global differential intensities into the input-segment basis. The orthogonal Hadamard transformation preserves the measurement-noise covariance, whereas the non-orthogonal random transformation introduces signal mixing and attenuation and modifies the noise statistics. The agreement between the analytical predictions and numerical results in Fig.~\ref{fig:numerical_noisy} therefore supports both physical mechanisms identified in this work: global modulation maintains an $N$-independent differential-intensity magnitude, while orthogonality enables signal reconstruction without noise amplification or the introduction of noise correlations.

The relative performance of the two global modulation schemes also depends on the regularization strength $\lambda$ used for random modulation. As shown in Sec.~6\ref{sec:regularization}, the optimal value of $\lambda$ depends strongly on the measurement-noise level. Stronger regularization can improve the enhancement factor under high-noise conditions but reduce it under low-noise conditions. With an appropriate choice of $\lambda$, random modulation can achieve enhancement factors comparable to those of Hadamard modulation. Hadamard modulation, however, preserves the measurement-noise covariance through a direct orthogonal transformation without requiring regularization.

\subsection{Experimental Results}

We next test whether the same physical mechanisms describe the experimentally observed noise robustness.

Figure~\ref{fig:exp_noisy} shows the experimentally measured enhancement factor as a function of the total number of controlled input segments $N$. The corresponding mean and standard deviation of $N'$ are presented in Figs.~\ref{fig:mean_Nprime_exp} and~\ref{fig:std_Nprime_exp}. The enhancement factor is calculated as $\eta=I_{\max}/I_{\mathrm{ref}}$, where $I_{\max}$ is the intensity measured at the target camera pixel after displaying the optimized DMD pattern, and $I_{\mathrm{ref}}$ is the ensemble-averaged reference intensity at the same pixel. The reference intensity is obtained by displaying a large number of random binary DMD patterns and averaging the corresponding intensities at the target pixel. Although the mean speckle intensity varies with $N$, as shown in
Fig.~\ref{fig:exp_global_mean_delta_I}(a), it is common to all three
modulation schemes at each value of $N$. The observed differences
among the modulation schemes therefore cannot be attributed solely
to differences in the overall detected intensity.

The experimental results reproduce the distinct enhancement-factor scalings predicted for global and local modulation. For both global modulation schemes, the enhancement factor increases approximately linearly with $N$, whereas local canonical modulation exhibits a substantially weaker dependence on $N$. This behavior is consistent with the experimentally measured differential-intensity statistics: $\langle|\Delta I|\rangle$ remains approximately independent of $N$ for both global modulation schemes, whereas it decreases with increasing $N$ for local canonical modulation. The corresponding experimental differential-intensity statistics are presented in Sec.~6\ref{sec:modulation_procedures}.

Because the experimentally measured $\langle|\Delta I|\rangle$ contains contributions from both the underlying differential intensity and measurement noise, it should not be interpreted directly as either the noise-free differential-intensity magnitude or the differential-intensity SNR. Nevertheless, its dependence on $N$ is consistent with the scaling relations established above. Global modulation maintains an approximately $N$-independent characteristic differential-intensity magnitude, whereas that of local canonical modulation decreases with increasing $N$. The resulting reduction in the differential-intensity SNR explains the weaker enhancement-factor scaling observed experimentally for local canonical modulation.

To quantitatively compare the experimental results with the analytical predictions, we introduce an effective SNR-scale parameter for each modulation scheme while keeping the remaining structure of the analytical framework unchanged. This parameter does not represent a specific microscopic noise source but instead characterizes the effective signal-to-noise level governing the binary decisions. For each of the two global modulation schemes, a single $N$-independent SNR-scale parameter is fitted to all 20 experimental measurements, comprising five independent focusing realizations at each of the four values $N=64,128,256,$ and $512$. The parameter is obtained by minimizing
\begin{equation}
\sum_{j=1}^{4}\sum_{i=1}^{5}
\left[
\eta_{\mathrm{model},ij}
-
\eta_{\mathrm{exp},ij}
\right]^2,
\end{equation}
where $\eta_{\mathrm{model},ij}$ and $\eta_{\mathrm{exp},ij}$ denote the analytical and experimentally measured enhancement factors, respectively, for realization $i$ at the $j$th value of $N$. For local canonical modulation, a single SNR-scale parameter is fitted using the same procedure, with one experimental realization at each of the four values of $N$.

The resulting scale parameters are $S_H=1.236$ for Hadamard modulation, $S_R=1.219$ for random modulation, and $S_C=7.446$ for local canonical modulation. Importantly, the fitted values for the two global modulation schemes are nearly identical, despite their distinct enhancement factors. The higher enhancement factors observed for Hadamard modulation therefore cannot be attributed simply to a larger fitted global SNR scale. Instead, the analytical model reproduces this difference through the different transformations of the measured global differential intensities, consistent with the role of orthogonality in preserving the effective differential-intensity SNR. The performance of random modulation also depends on the regularization strength $\lambda$ used in the reconstruction. Consequently, the observed separation between the two global modulation schemes reflects their reconstruction procedures under the present experimental conditions, rather than an unconditional enhancement advantage of Hadamard modulation. For local canonical modulation, $S_C$ is an $N$-independent scale parameter, whereas the effective differential-intensity SNR decreases as $S_C/\sqrt{N}$. The value of $S_C$ should therefore not be directly compared with those of $S_H$ and $S_R$.

Taken together, the numerical and experimental results support the two complementary physical mechanisms underlying noise robustness identified in the analytical framework. Global modulation maintains an $N$-independent characteristic differential-intensity magnitude, thereby preserving the enhancement-factor scaling with $N$. Orthogonality preserves the measurement-noise covariance during the transformation from global measurements to individual input-channel contributions, without requiring regularization. The observed differences among Hadamard, random, and canonical modulation can therefore be understood in terms of these two mechanisms rather than intrinsic differences in their noise-free enhancement-factor limits.

\section{Conclusion}

In conclusion, we have identified two complementary physical mechanisms governing noise robustness in binary-amplitude wavefront shaping: the scaling of the differential-intensity magnitude with the number of controlled input channels and the preservation of the differential-intensity SNR during the basis transformation. Our analytical framework connects the differential-intensity SNR to the probability of noise-induced binary decision errors and ultimately to the achievable enhancement factor, thereby establishing a direct link between measurement noise and wavefront-shaping performance.

The first mechanism governing noise robustness is the scaling of the differential-intensity magnitude. For fixed total incident power, the characteristic differential-intensity magnitude for global modulation remains independent of the number of controlled input channels $N$, whereas that for local canonical modulation decreases as $N^{-1/2}$. Numerical simulations and experiments confirm that this fundamental difference accounts for the contrasting noise sensitivities and enhancement-factor scaling of global and local modulation.

The second mechanism is the preservation of the differential-intensity SNR during the transformation from the measurement basis to the input-channel basis. Although both global modulation schemes produce $N$-independent characteristic differential-intensity magnitudes, their noise robustness also depends on the basis transformation. The orthogonal Hadamard transformation preserves the covariance of independent, equal-variance measurement noise, whereas regularized inversion of a non-orthogonal random basis introduces signal mixing and attenuation and modifies the noise statistics. Although the experimental separation between the two global modulation schemes is more modest than that observed numerically, the results support the role of orthogonality in preserving the differential-intensity SNR. An appropriately regularized random basis can achieve enhancement factors close to those of Hadamard modulation, but this requires selecting a regularization strength suited to the measurement-noise level. Hadamard modulation avoids this trade-off between reconstruction fidelity and noise sensitivity through a direct, parameter-free orthogonal transformation.

Although Gaussian measurement statistics were assumed to obtain an explicit relation between the differential-intensity SNR and the decision-error probability, the framework itself is not restricted to Gaussian noise. It extends to other differential-intensity distributions by evaluating the corresponding decision-error probabilities. These results establish a general design criterion for scalable noise robustness: maintaining an $N$-independent characteristic differential-intensity magnitude and preserving the corresponding SNR during the transformation from the measurement basis to the input-channel basis. Global orthogonal modulation satisfies both requirements and therefore emerges as a natural design principle for noise-robust binary-amplitude wavefront shaping.

\begin{figure*}[ht!]
\centering
\includegraphics[width=14cm]{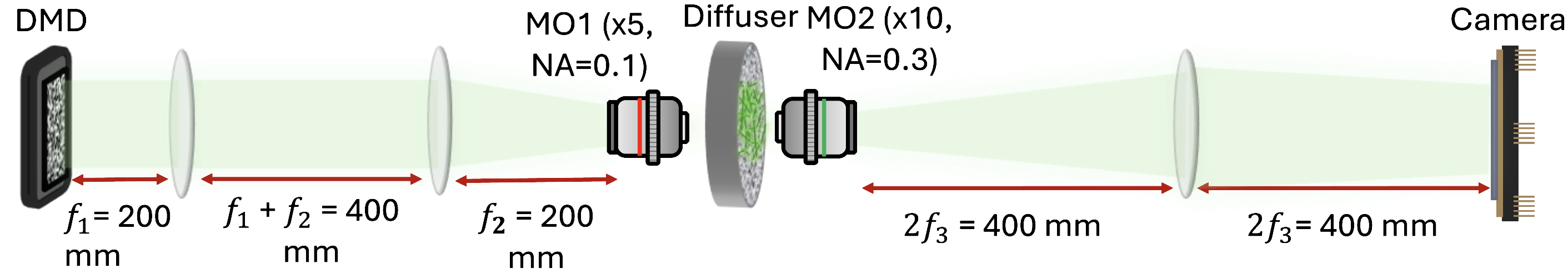}
\caption{Schematic of the experimental optical setup. The digital
micromirror device (DMD) modulates the incident optical field, which
is imaged onto the pupil plane of the first microscope objective by a
$4f$ relay system. The first microscope objective produces an optical field at the front surface of the diffuser that is proportional to the two-dimensional Fourier transform of the modulated field at the DMD plane. The transmitted field is
collected by the second microscope objective and relayed onto the
camera, which records the speckle-intensity distribution in the Fourier
plane of the back surface of the diffuser. The green rays indicate the
optical propagation path, and the red arrows denote the relevant
separations between optical elements.}
\label{fig:detailed_setup}
\end{figure*}

From an applications perspective, this principle enables scaling the number of controlled input channels without the progressive loss of decision reliability that limits local modulation. It is therefore relevant to high-speed DMD-based focusing, imaging, sensing, and communications through scattering media, as well as light control in multimode fibers, particularly when the available photon budget or detector SNR is limited.

From a fundamental perspective, suppressing noise-induced decision errors is essential for distinguishing limitations of the optimization protocol from the intrinsic properties of the scattering system. This enables quantitative comparisons with theoretical enhancement limits and the reliable use of the enhancement factor and its fluctuations as probes of extreme-eigenvalue statistics and long-range mesoscopic correlations in complex wave transport. Noise robustness is therefore not merely an implementation consideration but a prerequisite for scalable wavefront shaping and for probing the fundamental physics of disordered systems.

\section{Supplementary Information}
\label{sec:supplementary}

The following subsections provide supplementary information for ``Origins of noise robustness in binary-amplitude wavefront shaping.'' Section~\ref{sec:experimental_setup} describes the experimental setup used for the wavefront-shaping measurements. Section~\ref{sec:analytical_derivations} presents the analytical derivations and scaling relations underlying the theoretical framework. Section~\ref{sec:modulation_procedures} details the global Hadamard, global random, and local canonical modulation procedures and presents numerical and experimental results for their differential-intensity scaling. Section~\ref{sec:regularization} examines the effect of ridge regularization and the selection of the regularization parameter for random modulation. Section~\ref{sec:numerical_model} describes the numerical model and simulation procedures. Section~\ref{sec:N_prime_stats} presents numerical and experimental statistics of the number of ON input channels $N'$ for the three modulation schemes.

\subsection{Experimental setup}
\label{sec:experimental_setup}

The experimental setup is shown in Fig.~\ref{fig:detailed_setup}. A
continuous-wave laser (MGL-FN-532, CNI Laser;
$\lambda=532~\mathrm{nm}$) is used as the light source. The incident beam is expanded to cover the active modulation area of the DMD (V-9501 VIS, ViALUX; DLP9500BFLN, Texas Instruments), which contains $1920\times1080$ micromirrors with a pitch of $10.8~\mu\mathrm{m}$ and supports a full-array binary-pattern rate of $17.857~\mathrm{kHz}$. The DMD is operated in binary-amplitude mode:
micromirrors in the ON state direct the incident light into the optical
system, whereas those in the OFF state direct it away from the
collection path. The active DMD area is partitioned into independently controlled input segments, whose binary states are specified by the
modulation pattern displayed during each measurement.

The modulated optical field at the DMD plane is imaged onto the pupil
plane of a microscope objective (M-5X, Newport; $5\times$,
$\mathrm{NA}=0.10$) by a $4f$ relay system composed of two lenses with
focal lengths $f_1=f_2=200~\mathrm{mm}$. The front surface of the diffuser is positioned at the focal plane of the objective, where the optical field is proportional to the two-dimensional Fourier transform
of the modulated field at the DMD plane. The scattering sample is a mounted polymer engineered diffuser (ED1-C20-MD, Thorlabs) with a diameter of 1 inch and a circular scattering pattern of $20^{\circ}$. The transmitted field is collected by a second microscope objective
(N10X-PF, Nikon; $10\times$, $\mathrm{NA}=0.30$) and relayed by a
third lens with focal length $f_3=200~\mathrm{mm}$ onto a monochrome
CMOS camera (Alvium 1800 U-240m, Allied Vision), which contains
$1936\times1216$ pixels with a pixel pitch of
3.45~\textmu m. The camera records the speckle-intensity
distribution in the Fourier plane of the back surface of the diffuser
for each displayed DMD pattern. The generation and display of the DMD
patterns, camera acquisition, and processing of the measured intensities used for the modulation decisions are controlled in MATLAB.

\subsection{Analytical derivations and scaling relations}
\label{sec:analytical_derivations}

\subsubsection{Derivation of the enhancement factor with decision errors}
\label{sec:enhancement_derivation}

For ideal binary-amplitude wavefront shaping, the ensemble-averaged enhancement factor has previously been derived as

\begin{equation}
\eta_{\mathrm{ideal}}
=
1+\frac{N'-1}{\pi},
\label{eq:eta_ideal_si}
\end{equation}

where $N'$ is the number of input segments retained in the ON state
\cite{akbulut2011focusing}. Here, we briefly recall the part of this derivation
that is required to introduce imperfect binary decisions.

The optical field at the target output channel $m$ resulting from the $N'$ input segments in the ON state can be written as

\begin{equation}
E_m
=
\sum_{n=1}^{N'}
T_{mn},
\end{equation}

where

\begin{equation}
T_{mn}
=
|T_{mn}|e^{i\phi_n}.
\end{equation}
Here, $T_{mn}$ is the complex transmission coefficient connecting input segment $n$ to the target output channel $m$, with magnitude $|T_{mn}|$ and phase $\phi_n$.

A common normalization factor for the input-segment amplitudes is omitted here because it cancels in the ratio of the optimized and reference intensities.

The optimized intensity is

\begin{equation}
I_{m, \mathrm{opt}}
=
|E_m|^2
=
\left|
\sum_{n=1}^{N'}
|T_{mn}|e^{i\phi_n}
\right|^2.
\end{equation}

Expanding the modulus squared gives

\begin{equation}
I_{m, \mathrm{opt}}
=
\sum_{n=1}^{N'}
|T_{mn}|^2
+
\sum_{\substack{n,j=1\\n\neq j}}^{N'}
|T_{mn}||T_{mj}|
e^{i(\phi_n-\phi_j)}.
\label{eq:Iopt_expand}
\end{equation}
The first term represents the incoherent sum of the individual intensity contributions, whereas the second term accounts for interference between fields originating from different input segments.

We assume statistically independent and identically distributed circular complex Gaussian transmission coefficients, for which the magnitude and phase are statistically independent before optimization. Assuming that binary selection modifies the phase distribution without altering the magnitude statistics and that the selected contributions remain statistically independent, the ensemble-averaged optimized intensity becomes

\begin{equation}
\left\langle I_{\mathrm{opt}}\right\rangle
=
N'
\left\langle |T|^2\right\rangle
+
N'(N'-1)
\left\langle |T|\right\rangle^2
\left|
\left\langle e^{i\phi}\right\rangle
\right|^2.
\label{eq:Iopt_general_phase}
\end{equation}

Under ideal binary-amplitude optimization, the segments retained in the ON state have a positive field projection along the optimized field direction. Their phases, defined relative to the optimized field direction, are therefore assumed to be uniformly distributed over the interval

\begin{equation}
-\frac{\pi}{2}
<
\phi
<
\frac{\pi}{2}.
\end{equation}

The corresponding mean phasor is

\begin{equation}
\left\langle e^{i\phi}\right\rangle_{\mathrm{ideal}}
=
\frac{1}{\pi}
\int_{-\pi/2}^{\pi/2}
e^{i\phi}\,d\phi
=
\frac{2}{\pi}.
\label{eq:ideal_mean_phasor}
\end{equation}

Substituting this result into Eq.~(\ref{eq:Iopt_general_phase}) gives

\begin{equation}
\left\langle I_{\mathrm{opt}}\right\rangle_{\mathrm{ideal}}
=
N'
\left\langle |T|^2\right\rangle
+
N'(N'-1)
\left\langle |T|\right\rangle^2
\frac{4}{\pi^2}.
\label{eq:Iopt_ideal}
\end{equation}

For a random reference field with the same number $N'$ of ON input
segments, the phases are uniformly distributed over the full interval $(-\pi,\pi)$, so that the ensemble-averaged interference terms vanish. Thus,

\begin{equation}
\left\langle I_{\mathrm{ref}}\right\rangle
=
N'
\left\langle |T|^2\right\rangle.
\label{eq:Iref_ideal}
\end{equation}

For circular complex Gaussian transmission coefficients, $|T|$ follows
a Rayleigh distribution and

\begin{equation}
\frac{
\left\langle |T|\right\rangle^2
}{
\left\langle |T|^2\right\rangle
}
=
\frac{\pi}{4}.
\label{eq:rayleigh_ratio}
\end{equation}

Combining Eqs.~(\ref{eq:Iopt_ideal})--(\ref{eq:rayleigh_ratio}), we recover the ideal enhancement factor in Eq.~(\ref{eq:eta_ideal_si}),

\begin{equation}
\eta_{\mathrm{ideal}}
=
\frac{
\left\langle I_{\mathrm{opt}}\right\rangle_{\mathrm{ideal}}
}{
\left\langle I_{\mathrm{ref}}\right\rangle
}
=
1+\frac{N'-1}{\pi}.
\end{equation}

We now extend this result to imperfect binary decisions. Let $p$ denote the probability of an incorrect binary decision relative to the ideal binary selection. A correct decision, occurring with probability $1-p$, contributes to the
desired coherent field direction, whereas a wrong decision, occurring
with probability $p$, produces the opposite contribution. Therefore,
relative to the ideal coherent field, the ensemble-averaged signed
contribution of a binary decision is

\begin{equation}
(1-p)(+1)+p(-1)
=
1-2p.
\label{eq:net_decision_reliability}
\end{equation}

The origin of this factor can also be seen directly from the phase averages. Within the idealized half-plane selection model, we assume uniform phase distributions within the corresponding half-planes. For a correct decision, the retained segment lies in the desired half-plane, giving

\begin{equation}
\left\langle e^{i\phi}\right\rangle_{\mathrm{correct}}
=
\frac{2}{\pi}.
\end{equation}

For a wrong decision, the opposite half-plane is selected, giving

\begin{equation}
\left\langle e^{i\phi}\right\rangle_{\mathrm{wrong}}
=
-\frac{2}{\pi}.
\end{equation}

The mean phasor in the presence of decision errors is therefore

\begin{align}
\left\langle e^{i\phi}\right\rangle
&=
(1-p)\frac{2}{\pi}
+
p\left(-\frac{2}{\pi}\right)
\nonumber\\
&=
\frac{2}{\pi}(1-2p).
\label{eq:mean_phasor_with_errors}
\end{align}

This motivates the definition of the decision-reliability factor

\begin{equation}
r
\equiv
1-2p,
\label{eq:r_from_p_si}
\end{equation}

such that

\begin{equation}
\left\langle e^{i\phi}\right\rangle
=
r\frac{2}{\pi}.
\label{eq:mean_phasor_r}
\end{equation}

Thus, $r$ quantifies the fraction of the ideal coherent field amplitude retained after averaging over correct and incorrect binary decisions. In the ideal limit $p=0$, one has $r=1$, whereas for completely random decisions, $p=1/2$ and $r=0$.

Under the statistical independence assumption introduced above, the quadratic dependence on $r$ follows directly from the interference term in Eq.~(\ref{eq:Iopt_general_phase}). Substituting Eq.~(\ref{eq:mean_phasor_r}) gives

\begin{equation}
\left|
\left\langle e^{i\phi}\right\rangle
\right|^2
=
r^2\frac{4}{\pi^2}.
\end{equation}

Consequently,

\begin{equation}
\left\langle I_{\mathrm{opt}}\right\rangle
=
N'
\left\langle |T|^2\right\rangle
+
r^2
N'(N'-1)
\left\langle |T|\right\rangle^2
\frac{4}{\pi^2}.
\label{eq:Iopt_with_r}
\end{equation}

For a fixed number of ON input segments $N'$ and unchanged magnitude statistics, the incoherent intensity contribution remains unaffected by decision errors, whereas the coherent interference contribution is reduced by a factor $r^2$. Physically, this quadratic dependence arises because decision errors reduce the coherent field amplitude by a factor $r$.

Dividing Eq.~(\ref{eq:Iopt_with_r}) by the reference intensity in
Eq.~(\ref{eq:Iref_ideal}) gives

\begin{equation}
\eta
=
1+
r^2
(N'-1)
\frac{4}{\pi^2}
\frac{
\left\langle |T|\right\rangle^2
}{
\left\langle |T|^2\right\rangle
}.
\end{equation}

Using Eq.~(\ref{eq:rayleigh_ratio}), we finally obtain

\begin{equation}
\eta
=
1+
r^2\frac{N'-1}{\pi}.
\label{eq:eta_r_derived}
\end{equation}

In the experiments and numerical simulations, the decision reliability is segment-dependent because the differential-intensity statistics vary among input segments. To account for this variation, we introduce the effective contribution-weighted decision reliability factors $r^{(\mathrm G)}$ and $r^{(\mathrm C)}$, as defined in the main text. Within this effective description, these factors are substituted for $r$ in Eq.~(\ref{eq:eta_r_derived}) to predict the enhancement factor for each modulation scheme. For random modulation, this effective description does not explicitly account for reconstruction-induced sign errors or correlations between the noise-induced decision errors of different input segments.

\subsubsection{Differential intensity scaling with the number of controlled input channels $N$}
\label{sec:differentical_intensity_scaling}

To compare the characteristic differential-intensity scales of global
and local modulation, we first specify the normalization of the input
field. The input field is normalized such that an all-ON wavefront has unit total input power. Accordingly, each input segment in the ON state has a field amplitude of $1/\sqrt{N}$. A binary wavefront
containing $N'$ ON input segments therefore has a total input power of $N'/N$.

The basic difference between local and global modulation can be
understood from this normalization. The characteristic magnitude
of the field contribution from a single input segment scales as
$1/\sqrt{N}$. Local canonical modulation changes only one such
contribution at a time, whereas global modulation changes the
states of all $N$ input segments simultaneously. Because the
corresponding transmission coefficients have independent random
phases, the root-mean-square magnitude of the sum of these $N$
field contributions remains independent of $N$. The following
derivation makes this difference explicit.\\

\textbf{Local canonical modulation} \\

For local canonical modulation, consider changing the state of a single
input segment $n$. Let $E_m$ denote the optical field at the target output
channel $m$ before input segment $n$ is switched ON,

\begin{equation}
E_m
=
\frac{1}{\sqrt{N}}
\sum_{\substack{j\neq n\\j\in\mathrm{ON}}}
T_{mj}.
\label{eq:canonical_background_field}
\end{equation}

Switching segment $n$ ON adds only the field contribution of that
segment,

\begin{equation}
E_m
\longrightarrow
E_m+\frac{T_{mn}}{\sqrt{N}}.
\end{equation}

The corresponding change in intensity is therefore

\begin{align}
\Delta I_{mn}^{(\mathrm C)}
&=
\left|
E_m+\frac{T_{mn}}{\sqrt{N}}
\right|^2
-
|E_m|^2
\nonumber\\
&=
\frac{2}{\sqrt{N}}
\operatorname{Re}
\left(
E_m^*T_{mn}
\right)
+
\frac{|T_{mn}|^2}{N}.
\label{eq:canonical_deltaI_expand}
\end{align}

Equation~(\ref{eq:canonical_deltaI_expand}) contains two physically
different contributions. The first term is the interference between the
field of the changed segment and the pre-existing background field,
whereas the second term is the self-intensity of the changed segment.

The scaling of the first term depends on the characteristic magnitude of the background field $E_m$. To determine this magnitude, consider a
statistically random background containing $K$ ON input segments,
where $K$ is proportional to $N$. The characteristic field magnitude
contributed by each ON input segment scales as $1/\sqrt{N}$.
Since the transmission coefficients are statistically independent
and have random phases, the root-mean-square magnitude of the
background field scales as

\begin{equation}
\sqrt{\left\langle |E_m|^2\right\rangle}
\propto
\frac{\sqrt{K}}{\sqrt{N}}.
\label{eq:canonical_background_intuitive}
\end{equation}

Since $K\propto N$, we obtain

\begin{equation}
\sqrt{\left\langle |E_m|^2\right\rangle}
\propto N^0.
\label{eq:canonical_background_scaling}
\end{equation}

The same result follows directly from the second moment. Assuming
statistically independent, zero-mean transmission coefficients satisfying

\begin{equation}
\left\langle |T_{mn}|^2\right\rangle=1,
\end{equation}

we obtain

\begin{align}
\left\langle |E_{m}|^2\right\rangle
&=
\frac{1}{N}
\left\langle
\left|
\sum_{j\in\mathrm{ON}}
T_{mj}
\right|^2
\right\rangle
\nonumber\\
&=
\frac{1}{N}
\sum_{j\in\mathrm{ON}}
\left\langle |T_{mj}|^2\right\rangle
\nonumber\\
&=
\frac{K}{N}.
\label{eq:canonical_background_power}
\end{align}

The cross terms vanish in the ensemble average because different
transmission coefficients are statistically independent and have zero
mean. Since $K\propto N$, the mean background intensity
$\langle |E_m|^2\rangle$ is independent of $N$, consistent with
Eq.~(\ref{eq:canonical_background_scaling}).

We can now return to Eq.~(\ref{eq:canonical_deltaI_expand}).
Since the characteristic magnitudes of both $E_m$ and $T_{mn}$
are independent of $N$, the interference term scales as

\begin{equation}
\frac{2}{\sqrt{N}}
\operatorname{Re}
\left(
E_m^*T_{mn}
\right)
\propto N^{-1/2}.
\label{eq:canonical_interference_scaling}
\end{equation}

In contrast, the self-intensity term scales as

\begin{equation}
\frac{|T_{mn}|^2}{N}
\propto N^{-1}.
\label{eq:canonical_self_scaling}
\end{equation}

Thus, for sufficiently large $N$, the interference term dominates the
local differential intensity. The characteristic differential-intensity
magnitude for local canonical modulation therefore scales as

\begin{equation}
\left\langle
\left|\Delta I_{mn}^{(\mathrm C)}\right|
\right\rangle
\propto N^{-1/2}.
\label{eq:canonical_deltaI_scaling}
\end{equation}

The same scaling can be quantified more explicitly by evaluating the
variance of the dominant interference term. For the random initial background used here, approximately half of the
input segments are in the ON state, so that

\begin{equation}
K\simeq\frac{N}{2}.
\end{equation}

Equation~(\ref{eq:canonical_background_power}) then gives

\begin{equation}
\left\langle |E_{m}|^2\right\rangle
\simeq
\frac{1}{2}.
\end{equation}

For circular complex Gaussian $T_{mn}$, with $E_m$ statistically
independent of $T_{mn}$,

\begin{equation}
\operatorname{Var}
\left[
\operatorname{Re}
\left(
E_m^*T_{mn}
\right)
\right]
=
\frac{1}{2}
\left\langle |E_m|^2\right\rangle
\left\langle |T_{mn}|^2\right\rangle.
\label{eq:canonical_interference_variance}
\end{equation}

Using

\begin{equation}
\left\langle |E_m|^2\right\rangle
\simeq
\frac{1}{2},
\qquad
\left\langle |T_{mn}|^2\right\rangle
=
1,
\end{equation}

gives

\begin{equation}
\operatorname{Var}
\left[
\operatorname{Re}
\left(
E_m^*T_{mn}
\right)
\right]
\simeq
\frac{1}{4}.
\end{equation}

Keeping only the dominant interference contribution in
Eq.~(\ref{eq:canonical_deltaI_expand}),

\begin{equation}
\Delta I_{mn}^{(\mathrm C)}
\simeq
\frac{2}{\sqrt{N}}
\operatorname{Re}
\left(
E_m^*T_{mn}
\right).
\end{equation}

Since multiplying a random variable by a factor $a$ multiplies its
variance by $a^2$, we obtain

\begin{align}
\operatorname{Var}
\left(
\Delta I_{mn}^{(\mathrm C)}
\right)
&\simeq
\frac{4}{N}
\operatorname{Var}
\left[
\operatorname{Re}
\left(
E_m^*T_{mn}
\right)
\right]
\nonumber\\
&\simeq
\frac{4}{N}
\frac{1}{4}
\nonumber\\
&=
\frac{1}{N}.
\label{eq:canonical_deltaI_variance}
\end{align}

The characteristic root-mean-square differential intensity therefore
obeys

\begin{equation}
\sqrt{
\left\langle
\left(
\Delta I_{mn}^{(\mathrm C)}
\right)^2
\right\rangle
}
\propto
\frac{1}{\sqrt{N}}.
\label{eq:canonical_deltaI_rms}
\end{equation}

Thus, both the direct scaling argument and the variance calculation
show that, under a statistically random background field, the
characteristic differential-intensity magnitude for local canonical
modulation scales as $N^{-1/2}$.\\

\textbf{Global modulation} \\

The situation is different for global modulation. Instead of changing a single input segment, each differential measurement compares two complementary wavefronts whose states differ across all $N$ input segments.

For a Hadamard pattern $n'$, the two complementary target fields are

\begin{equation}
E_{mn'}^+
=
\frac{1}{\sqrt{N}}
\sum_{n:H_{n'n}>0}
T_{mn},
\label{eq:global_field_plus}
\end{equation}

and

\begin{equation}
E_{mn'}^-
=
\frac{1}{\sqrt{N}}
\sum_{n:H_{n'n}<0}
T_{mn}.
\label{eq:global_field_minus}
\end{equation}

The same scaling argument applies to random modulation by replacing
$H_{n'n}$ with $R_{n'n}$.

For a balanced global pattern, each complementary state contains
$N/2$ ON input segments. The characteristic field magnitude
contributed by each input segment scales as $1/\sqrt{N}$.
Since the transmission coefficients are statistically independent
and have random phases, the root-mean-square magnitude of each
complementary field scales as

\begin{equation}
\sqrt{\left\langle |E_{mn'}^\pm|^2\right\rangle}
\propto
\frac{\sqrt{N/2}}{\sqrt{N}}
\propto N^0.
\label{eq:global_field_intuitive}
\end{equation}

The same result follows from the second moment. Using statistically
independent, zero-mean transmission coefficients satisfying
$\langle |T_{mn}|^2\rangle=1$,

\begin{align}
\left\langle
|E_{mn'}^+|^2
\right\rangle
&=
\frac{1}{N}
\sum_{n:H_{n'n}>0}
\left\langle |T_{mn}|^2\right\rangle
\nonumber\\
&=
\frac{1}{N}\frac{N}{2}
\nonumber\\
&=
\frac{1}{2},
\end{align}

and similarly,

\begin{equation}
\left\langle
|E_{mn'}^-|^2
\right\rangle
=
\frac{1}{2}.
\end{equation}

Thus, the characteristic magnitudes of both complementary
fields are independent of $N$.

The measured global differential intensity is

\begin{equation}
\Delta I_{mn'}^{(\mathrm G)}
=
|E_{mn'}^+|^2
-
|E_{mn'}^-|^2.
\label{eq:global_deltaI}
\end{equation}

To determine its characteristic magnitude more explicitly, we consider
its variance. Under the circular-complex Gaussian approximation, each
complementary field is a complex Gaussian variable with

\begin{equation}
\left\langle
|E_{mn'}^\pm|^2
\right\rangle
=
\frac{1}{2}.
\end{equation}

The corresponding intensity is exponentially distributed. For an
exponentially distributed intensity, the variance is equal to the square
of its mean, giving

\begin{equation}
\operatorname{Var}
\left(
|E_{mn'}^\pm|^2
\right)
=
\left(
\left\langle
|E_{mn'}^\pm|^2
\right\rangle
\right)^2
=
\frac{1}{4}.
\end{equation}

The two complementary fields are formed from disjoint sets of
statistically independent transmission coefficients and are therefore
statistically independent. Their intensities are consequently also
independent. Thus,

\begin{align}
\operatorname{Var}
\left(
\Delta I_{mn'}^{(\mathrm G)}
\right)
&=
\operatorname{Var}
\left(
|E_{mn'}^+|^2
\right)
+
\operatorname{Var}
\left(
|E_{mn'}^-|^2
\right)
\nonumber\\
&=
\frac{1}{4}
+
\frac{1}{4}
\nonumber\\
&=
\frac{1}{2}.
\label{eq:global_deltaI_variance}
\end{align}

Since the two complementary states have the same mean intensity,

\begin{equation}
\left\langle
\Delta I_{mn'}^{(\mathrm G)}
\right\rangle
=
\left\langle
|E_{mn'}^+|^2
\right\rangle
-
\left\langle
|E_{mn'}^-|^2
\right\rangle
=
0.
\end{equation}

Therefore,

\begin{equation}
\left\langle
\left(
\Delta I_{mn'}^{(\mathrm G)}
\right)^2
\right\rangle
=
\operatorname{Var}
\left(
\Delta I_{mn'}^{(\mathrm G)}
\right)
=
\frac{1}{2}.
\end{equation}

For balanced complementary patterns, the root-mean-square
global differential intensity is therefore independent of $N$,

\begin{equation}
\sqrt{
\left\langle
\left(
\Delta I_{mn'}^{(\mathrm G)}
\right)^2
\right\rangle
}
=
\frac{1}{\sqrt{2}}.
\label{eq:global_deltaI_rms}
\end{equation}

Thus, the characteristic global differential-intensity magnitude
scales as

\begin{equation}
\sqrt{
\left\langle
\left(
\Delta I_{mn'}^{(\mathrm G)}
\right)^2
\right\rangle
}
\propto N^0.
\label{eq:global_deltaI_scaling}
\end{equation}

\begin{figure*}[ht!]
\centering
\includegraphics[width=\linewidth]{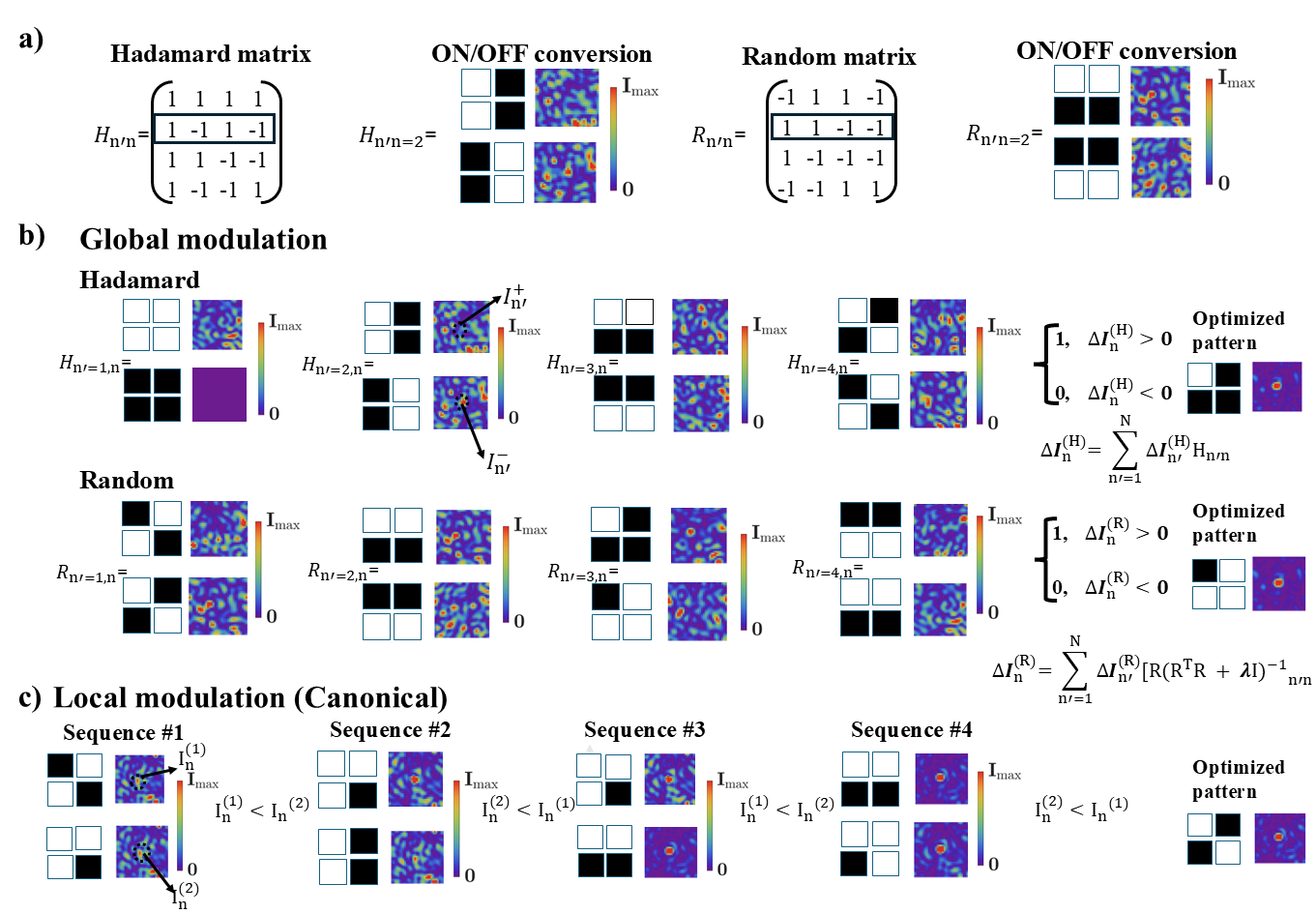}
\caption{Detailed schematic of the optimization procedures.
(a) Construction of the complementary binary DMD patterns used for
global modulation. For both the Hadamard and random matrices, each
matrix row is converted into a pair of binary patterns by mapping the
positive and negative entries to complementary micromirror states.
The corresponding transmitted speckle-intensity distributions are
recorded for each displayed pattern. (b) Global Hadamard and random
modulation. For each measurement index $n'$, the two complementary
patterns are displayed sequentially, and the target intensities
$I_{mn'}^{+}$ and $I_{mn'}^{-}$ are measured. The measured differential intensities are transformed to the input-segment domain using the transpose of the Hadamard matrix or ridge-regularized inversion of the random matrix. The sign of each reconstructed differential intensity determines the final ON or OFF state
of the corresponding input segment. (c) Local canonical modulation.
Each input segment is modulated individually, and the target intensities
measured before and after modulation are compared. The state yielding
the higher target intensity is retained before proceeding to the next
segment. Repeating this sequential comparison for all input segments
produces the optimized binary pattern. The camera images illustrate
representative measured speckle-intensity distributions, with a bright
focus appearing at the selected target position after optimization.}
\label{fig:algorithm}
\end{figure*}

The physical origin of this difference is that local canonical
modulation changes only one field contribution, whose characteristic
magnitude scales as $1/\sqrt{N}$. Its interference with an
$N$-independent background field produces a differential intensity
with the same $N^{-1/2}$ scaling. In contrast, global modulation
changes all $N$ input segments simultaneously, producing an
$N$-independent characteristic differential-intensity magnitude.

Combining the local and global results gives

\begin{equation}
\sqrt{\left\langle
\left(\Delta I_{mn}^{(\mathrm C)}\right)^2
\right\rangle}
\propto N^{-1/2},
\qquad
\sqrt{\left\langle
\left(\Delta I_{mn'}^{(\mathrm G)}\right)^2
\right\rangle}
\propto N^0.
\label{eq:global_local_scaling_summary}
\end{equation}

Consequently, the ratio of the characteristic global and local
canonical differential-intensity magnitudes scales as

\begin{equation}
\frac{
\sqrt{\left\langle
\left(\Delta I_{mn'}^{(\mathrm G)}\right)^2
\right\rangle}
}{
\sqrt{\left\langle
\left(\Delta I_{mn}^{(\mathrm C)}\right)^2
\right\rangle}
}
\propto \sqrt{N}.
\label{eq:global_local_deltaI_ratio}
\end{equation}

The local $N^{-1/2}$ scaling derived above describes the
characteristic differential-intensity magnitude for a statistically
random background containing a number of ON input segments
proportional to $N$ under the stated input normalization. During
sequential canonical optimization, the background field evolves as
accepted segment updates accumulate and is therefore not
statistically identical at every step. The result should consequently
be interpreted as the characteristic differential-intensity scaling
under a statistically random background, rather than as an exact
statement for every individual update along the optimization trajectory.

\subsection{Modulation procedures}
\label{sec:modulation_procedures}

\subsubsection{Global and local modulation procedures}
\label{sec:measurement_procedures}

The modulation procedures used for global Hadamard, global random, and local canonical modulation are summarized in Fig.~\ref{fig:algorithm}. In all three methods, the objective is to determine the binary input pattern that maximizes the intensity at a selected target camera pixel. The white and black squares in Fig.~\ref{fig:algorithm} represent the ON and OFF states of the DMD segments, respectively, while the corresponding camera images show the measured speckle-intensity distributions.

For global modulation, the measurement patterns are generated from an
$N\times N$ Hadamard matrix $H$ or random binary matrix $R$. The Hadamard matrix is normalized such that
\begin{equation}
H^{\mathrm T}H=I,
\end{equation}
and therefore has entries $H_{n'n}=\pm1/\sqrt{N}$. The random matrix is normalized using the same entry magnitude, such that $R_{n'n}=\pm1/\sqrt{N}$, but is generally non-orthogonal, with $R^{\mathrm T}R\neq I$. Here, $n'=1,\ldots,N$ denotes the global
measurement index and $n=1,\ldots,N$ denotes the physical input-segment
index. The normalization does not affect the displayed DMD patterns,
which are determined only by the signs of the matrix entries.

As illustrated in Fig.~\ref{fig:algorithm}(a), each matrix row is converted into two complementary binary DMD patterns. For the first pattern, the positive and negative matrix entries are mapped to the ON and OFF states, respectively. These assignments are reversed in the complementary pattern, such that the binary states of all $N$ input segments differ between the two patterns.

For Hadamard modulation, the two complementary patterns associated
with row $n'$ of $H$ are displayed sequentially. The target intensities
measured for these patterns are denoted by $I_{mn'}^{+}$ and
$I_{mn'}^{-}$, and the corresponding measured differential intensity is
\begin{equation}
\widetilde{\Delta I}_{mn'}^{(\mathrm H)}
=
I_{mn'}^{+}-I_{mn'}^{-}.
\end{equation}
For notational simplicity, the output-channel index $m$ is
omitted where appropriate. After all $N$ differential measurements have been acquired, the differential-intensity vector is transformed from the modulation-basis domain to the input-segment domain according to
\begin{equation}
\widetilde{\boldsymbol{\Delta I}}_{\mathrm{seg}}^{(\mathrm H)}
=
H^{\mathrm T}
\widetilde{\boldsymbol{\Delta I}}_{\mathrm{meas}}^{(\mathrm H)}.
\end{equation}
Equivalently, for input segment $n$,
\begin{equation}
\widetilde{\Delta I}_{n}^{(\mathrm H)}
=
\sum_{n'=1}^{N}
H_{n'n}\widetilde{\Delta I}_{n'}^{(\mathrm H)}.
\end{equation}
The final state of segment $n$ is determined by the sign of
$\widetilde{\Delta I}_{n}^{(\mathrm H)}$: a positive value assigns the
segment to the ON state, whereas a negative value assigns it to the
OFF state. Applying this decision to all input segments produces the
optimized binary input pattern.

\begin{figure}[H]
\centering
\includegraphics[width=\linewidth]{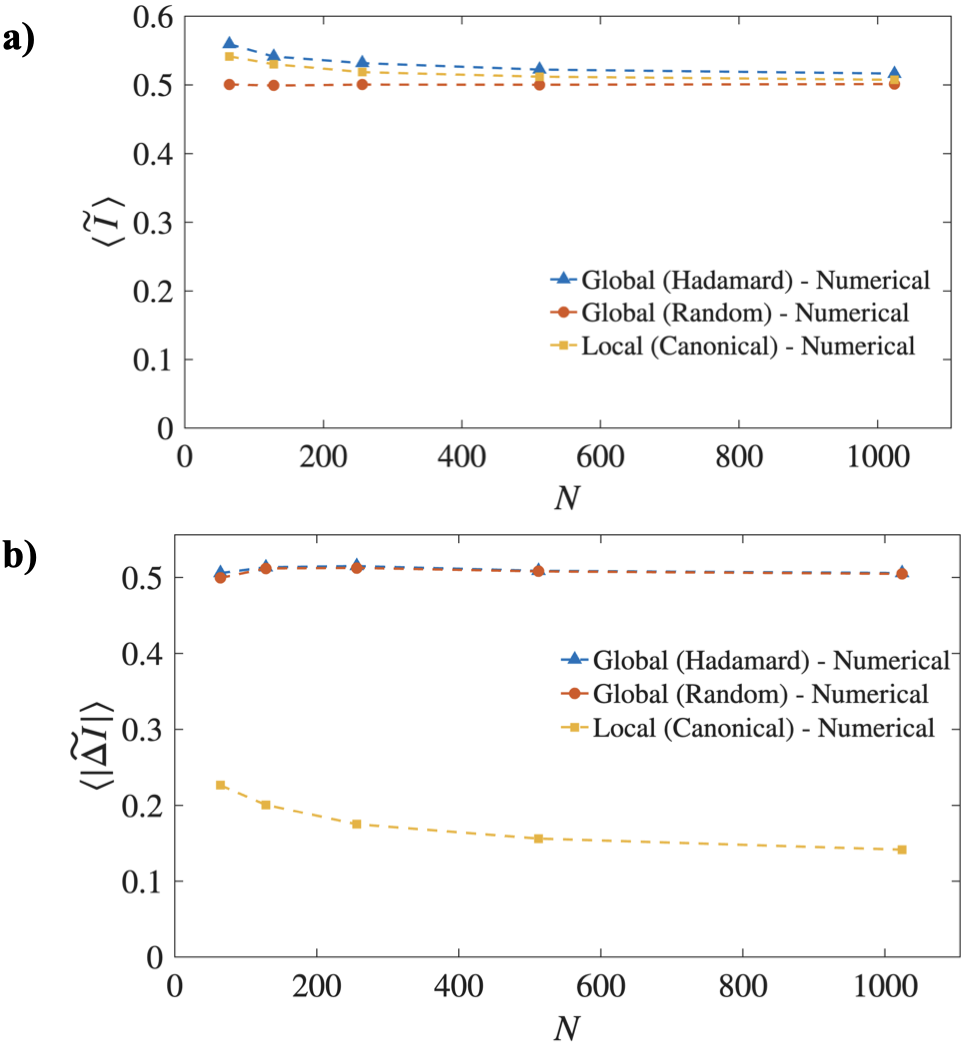}
\caption{Numerical results for the mean target intensity and mean
absolute differential intensity as a function of the number of
controlled input segments $N$. (a) Numerically calculated mean target intensity, $\langle \widetilde{I}\rangle$, as a function of $N$. The
mean intensity remains approximately independent of $N$ and nearly
identical for the three methods. (b) Mean absolute differential intensity in the presence of measurement noise, $\langle|\widetilde{\Delta I}|\rangle$, as a function of $N$ for $\sigma=0.075$. The mean absolute differential intensity remains approximately independent of $N$ for both global modulation schemes, whereas it decreases with increasing $N$ for local canonical modulation. In both panels, blue triangles, red circles, and orange squares represent global Hadamard, global random, and local canonical
modulation, respectively, and the dashed lines connect the data
points as guides to the eye.}
\label{fig:num_global_mean_delta_I}
\end{figure}

The complementary measurements for global random modulation are
performed in the same manner. For each row $n'$ of $R$, the measured
differential intensity is
\begin{equation}
\widetilde{\Delta I}_{mn'}^{(\mathrm R)}
=
I_{mn'}^{+}-I_{mn'}^{-}.
\end{equation}
To stabilize the inversion of the non-orthogonal random matrix $R$,
the input-segment differential intensities are reconstructed using
ridge-regularized inversion,
\begin{equation}
\widetilde{\boldsymbol{\Delta I}}_{\mathrm{seg}}^{(\mathrm R)}
=
\left(R^{\mathrm T}R+\lambda I\right)^{-1}R^{\mathrm T}
\widetilde{\boldsymbol{\Delta I}}_{\mathrm{meas}}^{(\mathrm R)},
\end{equation}
where $\lambda$ is the ridge-regularization strength. For the numerical and experimental results presented in the main text,
the regularization strength is fixed at $\lambda=0.05$. As in the Hadamard method, the sign of each reconstructed differential intensity determines the final ON or OFF state of the corresponding input segment.

\begin{figure}[H]
\centering
\includegraphics[width=\linewidth]{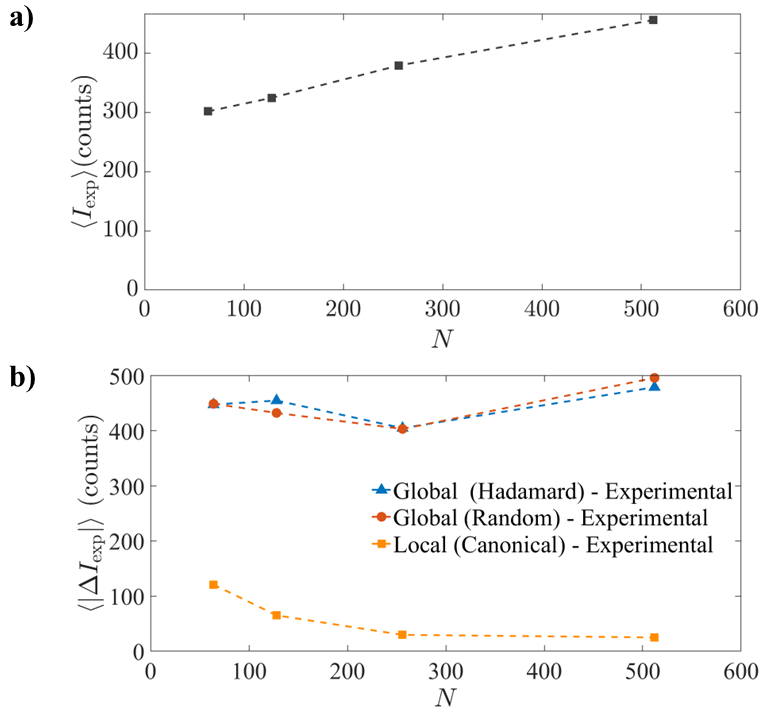}
\caption{Experimental results for the mean target intensity and mean
absolute differential intensity as a function of the number of
controlled input segments $N$.
(a) Mean experimental target intensity, $\langle I_{\mathrm{exp}}\rangle$, as a function of $N$.
Because the same mean target intensity applies to the Hadamard, random, and
canonical measurements at each value of $N$, a single common curve is shown.
(b) Experimentally measured mean absolute differential intensity,
$\langle|\Delta I_{\mathrm{exp}}|\rangle$, as a function of $N$.
Blue triangles, red circles, and orange squares represent global Hadamard,
global random, and local canonical modulation, respectively. The mean absolute differential intensities for the two global
modulation schemes are comparable and remain approximately
independent of $N$, whereas the mean absolute differential
intensity for local canonical modulation decreases with
increasing $N$. In both panels, the
dashed lines connect the data points as guides to the eye. Experimental
intensities are reported in detector counts.}
\label{fig:exp_global_mean_delta_I}
\end{figure}

For local canonical modulation, the input segments are modulated
individually. The procedure starts from a random binary pattern,
and the input segments are evaluated sequentially in a fixed
spatial order. For each segment $n$, the target intensity
$I_{mn}^{(1)}$ is first measured in its current state. The segment is then
modulated to the complementary state, and the target intensity $I_{mn}^{(2)}$ is measured. The corresponding differential intensity is
defined as
\begin{equation}
\widetilde{\Delta I}_{mn}^{(\mathrm C)}
=
I_{mn}^{(2)}-I_{mn}^{(1)}.
\end{equation}
If $\widetilde{\Delta I}_{mn}^{(\mathrm C)}>0$, the modulated state is retained; otherwise, the segment is restored to its previous state.

\subsubsection{Numerical and experimental differential-intensity scaling}
\label{sec:intensity_scaling}

The different noise sensitivities of global and local modulation can
be understood by examining the differential intensity used for each
binary decision. Before comparing the differential-intensity magnitudes, we first examine whether their dependence on the number of controlled input segments $N$ can be attributed to variations in the overall intensity level.

Figure~\ref{fig:num_global_mean_delta_I}(a) shows the numerically calculated mean target intensity,
$\langle\widetilde{I}\rangle$, for Hadamard, random, and canonical modulation. The mean intensity remains
approximately independent of $N$ and is nearly identical for the three
methods. The differences among the differential-intensity magnitudes of
the three modulation schemes therefore cannot be attributed to
differences in their mean intensity levels.

Figure~\ref{fig:num_global_mean_delta_I}(b) shows the mean absolute
measured differential intensity,
$\langle|\widetilde{\Delta I}|\rangle$, for $\sigma=0.075$.
For both global modulation schemes, the mean absolute differential
intensity remains approximately independent of $N$, with Hadamard
and random modulation exhibiting comparable values. In contrast,
the mean absolute differential intensity for local canonical
modulation decreases with increasing $N$ and remains substantially
smaller than that of the global modulation schemes. This behavior
is consistent with the distinct differential-intensity scaling
of global and local modulation discussed in the main text. Because the measured differential intensity includes both the
noise-free differential intensity and additive measurement noise,
$\langle|\widetilde{\Delta I}|\rangle$ should not be interpreted
as a direct measure of $\langle|\Delta I|\rangle$.

In the numerical model, independent additive Gaussian noise with
standard deviation $\sigma=0.075$ is added to each of the two intensity
measurements. Because the noise contributions to the two intensity measurements are statistically independent, the noise variance of their difference is
\begin{equation}
\sigma_{\Delta}^{2}
=
\sigma^{2}+\sigma^{2}
=
2\sigma^{2},
\end{equation}
and the corresponding standard deviation is
\begin{equation}
\sigma_{\Delta}
=
\sqrt{2}\sigma.
\end{equation}

Since the measurement-noise level is independent of $N$, the
differential-intensity noise standard deviation also remains
constant as the number of controlled input segments increases.
For both global modulation schemes, the characteristic magnitude
of the noise-free differential intensity remains approximately
independent of $N$. Consequently, the characteristic
differential-intensity SNR in the modulation-basis domain
also remains approximately independent of $N$.

For local canonical modulation, in contrast, the underlying
differential-intensity magnitude decreases approximately as
$1/\sqrt{N}$. Consequently, its magnitude becomes progressively
smaller relative to the measurement noise as $N$ increases.
This reduction in differential-intensity SNR decreases the
reliability of the binary decisions, explaining the greater
sensitivity of local modulation to measurement noise.

The corresponding experimental measurements are presented in Fig.~\ref{fig:exp_global_mean_delta_I}.
Figure~\ref{fig:exp_global_mean_delta_I}(a) shows the experimentally measured mean intensity,
$\langle I_{\mathrm{exp}}\rangle$, as a function of $N$. Although the
mean intensity was adjusted to achieve comparable values across the
investigated range of $N$, a systematic increase remains. This
variation is common to all three modulation schemes at each value
of $N$ and therefore cannot account for the substantial differences
among their differential-intensity magnitudes at a given $N$.

\begin{figure}[H]
\centering
\includegraphics[width=\linewidth]{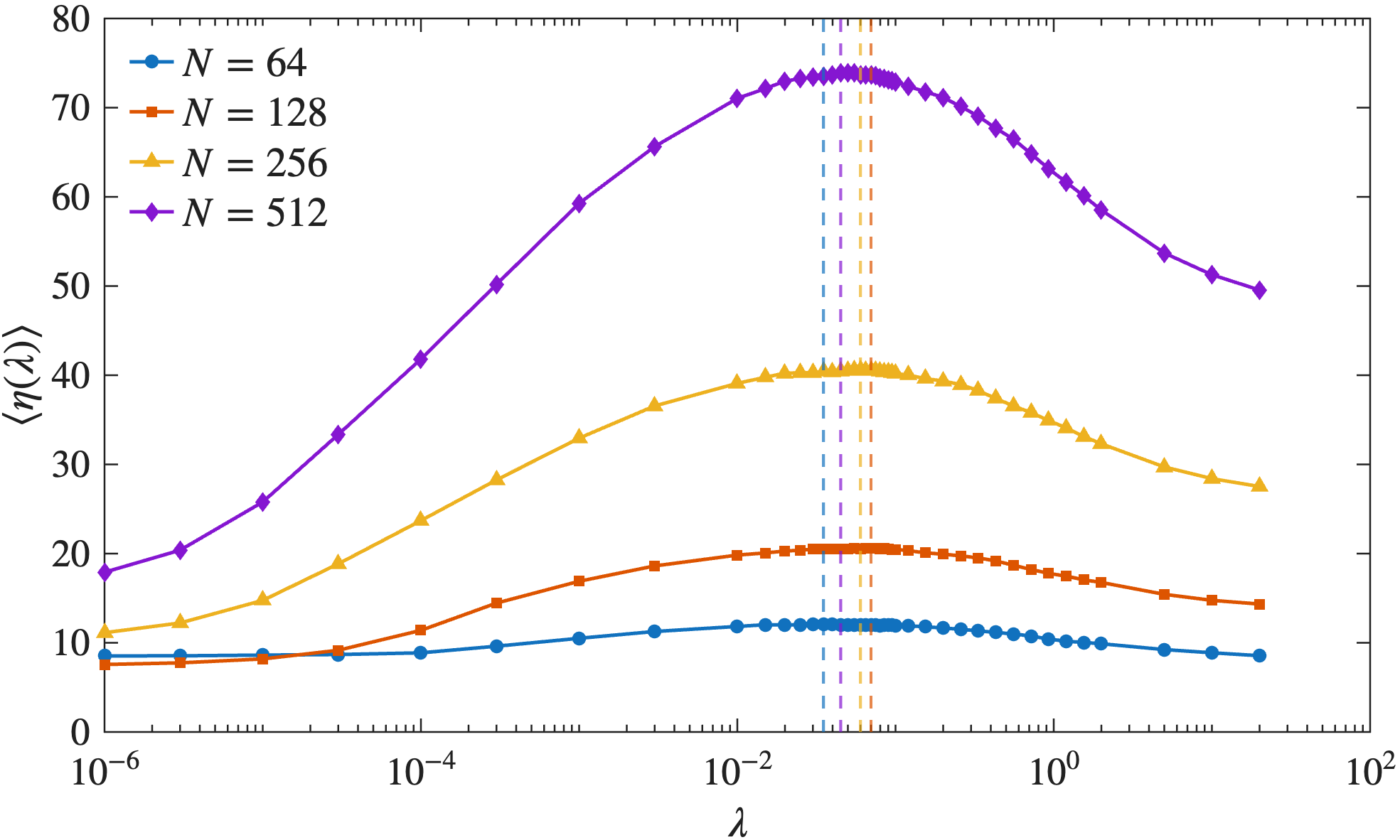}
\caption{Dependence of the enhancement factor for global random
modulation on ridge regularization for different numbers of
controlled input segments. Mean enhancement factor as a function
of the ridge-regularization parameter $\lambda$ for $N=64$, $128$,
$256$, and $512$ at a fixed measurement-noise standard deviation
$\sigma=0.075$. Dashed vertical lines indicate the value of
$\lambda$ that maximizes the mean enhancement factor for each $N$.}
\label{fig:lambda_enhancement_diff_N}
\end{figure}

Figure~\ref{fig:exp_global_mean_delta_I}(b) shows the experimentally
measured mean absolute differential intensity. The mean absolute differential intensities for global Hadamard and global random modulation are comparable and remain approximately independent of $N$, apart from experimental fluctuations. In contrast, the corresponding magnitude for local canonical modulation decreases substantially with increasing $N$. This behavior is consistent with the expected weakening of the local differential intensity as the contribution from an individual controlled segment decreases. Unlike in the numerical model, the experimental noise level is not independently quantified here. The experimental measurements therefore demonstrate the contrasting $N$ dependence of the differential-intensity magnitudes for global and local modulation, rather than providing a quantitative determination of their differential-intensity SNRs.

\subsection{Effect of ridge regularization on random-basis reconstruction}
\label{sec:regularization}

For global random modulation, the measured differential intensities
must be transformed from the modulation-basis domain to the input-segment domain before the binary decisions can be made. For a fixed target output channel $m$, whose index is omitted for notational simplicity, the reconstructed differential intensity
associated with input segment $n$ is given by

\begin{equation}
\widetilde{\Delta I}_{n}^{(\mathrm{R})}
=
\sum_{n'=1}^{N}
\widetilde{\Delta I}_{n'}^{(\mathrm{R})}
\left[
R
\left(
R^{\mathrm T}R+\lambda I
\right)^{-1}
\right]_{n'n},
\label{eq:random_ridge_reconstruction}
\end{equation}
where $n'$ denotes the random-pattern index, $n$ denotes the input-segment index, $R$ is the normalized random matrix, and $\lambda$ is the ridge-regularization parameter.

Figure~\ref{fig:lambda_enhancement_diff_N} shows the mean enhancement
factor for global random modulation as a function of $\lambda$ for
$N=64$, $128$, $256$, and $512$, with the measurement-noise standard
deviation fixed at $\sigma=0.075$.

\begin{figure}[H]
\centering
\includegraphics[width=\linewidth]{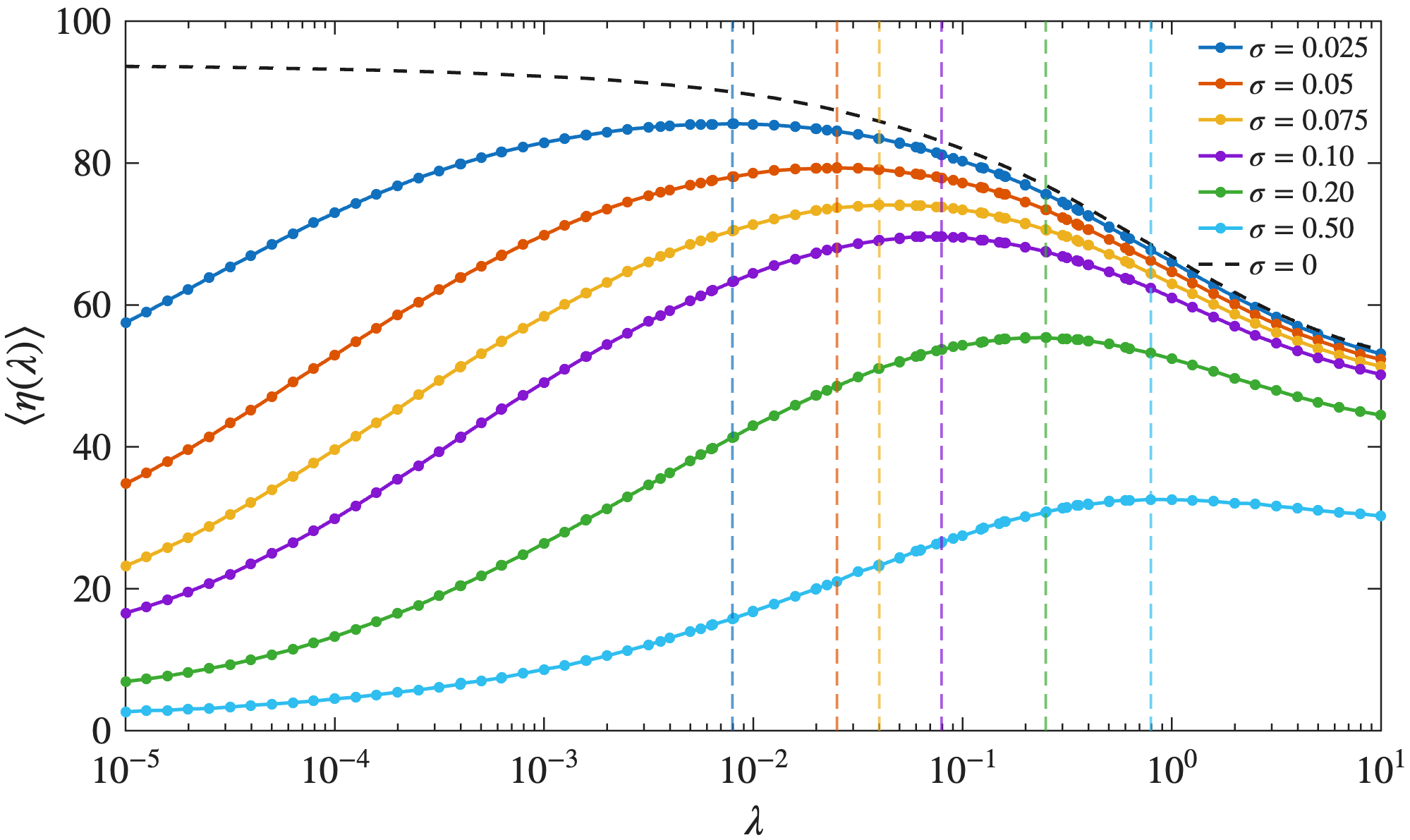}
\caption{Noise dependence of the optimal ridge-regularization
strength for global random modulation. Mean enhancement factor
as a function of $\lambda$ for several measurement-noise standard
deviations $\sigma$ at $N=512$. Dashed vertical lines indicate
the value of $\lambda$ that maximizes the mean enhancement factor
for each noise level. The dashed black curve shows the corresponding
mean enhancement factor in the absence of measurement noise
($\sigma=0$).}
\label{fig:lambda_enhancement_diff_sigma}
\end{figure}

\begin{figure}[H]
\centering
\includegraphics[width=\linewidth]{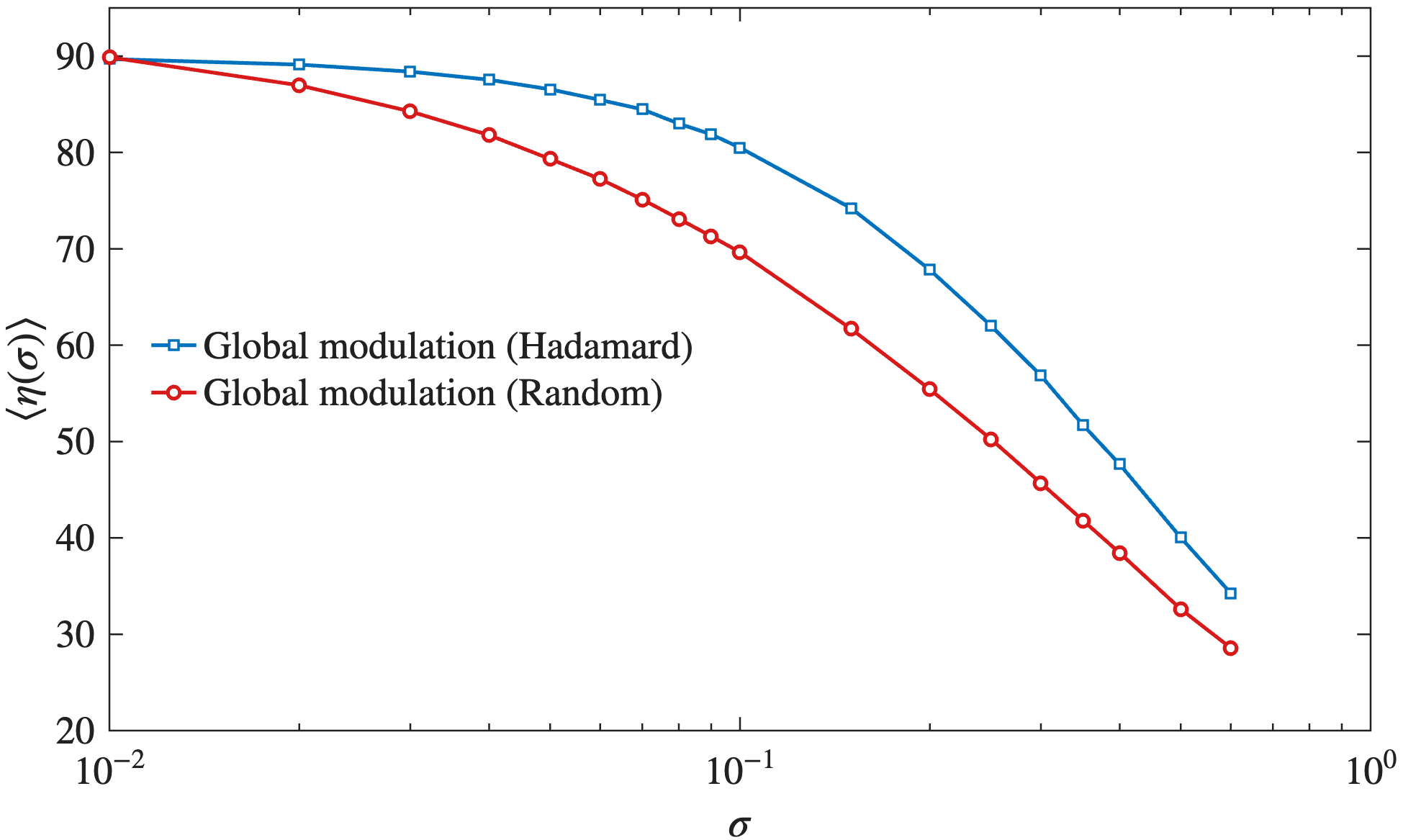}
\caption{Dependence of the enhancement factor on measurement noise.
Mean enhancement factor for global Hadamard and global random
modulation as a function of the measurement-noise standard
deviation $\sigma$ at $N=512$. For each value of $\sigma$,
the result for global random modulation is obtained using the
optimal regularization strength $\lambda=\lambda_{\mathrm{opt}}(\sigma)$
that maximizes the mean enhancement factor.}
\label{fig:sigma_enhancement}
\end{figure}

For every $N$, the mean enhancement factor first increases
with $\lambda$, reaches a broad maximum, and subsequently decreases for stronger regularization. The initial increase reflects the suppression of noise amplification by ridge regularization, whereas excessive regularization introduces reconstruction bias that can alter the signs of the reconstructed differential intensities and thereby reduce the enhancement factor.

Although the mean enhancement factor increases strongly with $N$,
the positions of the maxima remain within a relatively narrow
range of $\lambda$. The dashed vertical lines indicate the value
of $\lambda$ that maximizes the mean enhancement factor for each
$N$. Thus, within the investigated range of $N$, the optimal
regularization strength shows only a weak dependence on the
number of controlled input segments. The value $\lambda=0.05$
used in the main numerical comparison lies within the broad
maximum region for all four values of $N$.

These numerical results suggest that, under the present normalization
and within the investigated parameter ranges, the optimal regularization strength is more sensitive to the measurement-noise level than to the number of controlled input segments.

To examine the role of noise directly, we fix $N=512$ and repeat the $\lambda$ sweep for several measurement-noise standard deviations $\sigma$, as shown in Figure~\ref{fig:lambda_enhancement_diff_sigma}.

As the measurement-noise standard deviation $\sigma$ increases,
the optimal regularization strength systematically shifts toward
larger values of $\lambda$, while the maximum achievable
mean enhancement factor decreases. A regularization strength
that improves the enhancement factor at high noise levels can
therefore reduce the enhancement factor at low noise levels.

Under the present normalization and within the investigated
parameter ranges, the optimal regularization strength depends
strongly on the measurement-noise standard deviation $\sigma$.
We therefore regard

\begin{equation}
\lambda_{\mathrm{opt}}
\simeq
\lambda_{\mathrm{opt}}(\sigma).
\end{equation}

as a noise-dependent reconstruction parameter rather than
a universal constant.

Finally, Fig.~\ref{fig:sigma_enhancement} compares the mean
enhancement factors for global Hadamard and global random
modulation as a function of $\sigma$. For global random
modulation, the optimal regularization strength
$\lambda_{\mathrm{opt}}(\sigma)$ is used at each noise level.

At low noise levels, the two global modulation schemes yield
similar mean enhancement factors. As the measurement-noise
standard deviation $\sigma$ increases, the mean enhancement
factors of both schemes decrease.

These results highlight an additional advantage of Hadamard
modulation: while random modulation requires selecting a
regularization strength appropriate for the measurement-noise
level, the orthogonality of the Hadamard basis enables direct
reconstruction without regularization.

\subsection{Numerical model and simulation procedures}
\label{sec:numerical_model}

The numerical simulations were performed for $N=64,128,256,512,$ and $1024$ controlled input segments. The transmission matrix $T$ connects $N$ input segments to $M=100\times100$ output pixels, with $T_{mn}$ denoting the transmission coefficient from input segment $n$ to output pixel $m$. Before introducing spatial correlations, the transmission coefficients were generated as circular complex Gaussian random variables,

\begin{equation}
T_{mn}
=
\frac{X_{mn}+iY_{mn}}{\sqrt{2}},
\end{equation}

where $X_{mn}$ and $Y_{mn}$ are independent standard normal random variables. Therefore,

\begin{equation}
\left\langle T_{mn}\right\rangle=0,
\end{equation}

with

\begin{equation}
\mathrm{Var}\!\left[\mathrm{Re}(T_{mn})\right]
=
\mathrm{Var}\!\left[\mathrm{Im}(T_{mn})\right]
=
\frac{1}{2},
\end{equation}

and consequently,

\begin{equation}
\left\langle |T_{mn}|^2\right\rangle=1.
\end{equation}

To introduce a finite spatial correlation length in the output speckle field, the field associated with each input segment was spatially filtered to give a speckle-grain FWHM of approximately $5$ output pixels. Following spatial filtering, each transmission-matrix column was normalized independently according to

\begin{equation}
T_{mn}
\longrightarrow
\frac{T_{mn}}
{
\sqrt{
\frac{1}{M}
\sum_{m'=1}^{M}
|T_{m'n}|^2
}
},
\end{equation}

such that

\begin{equation}
\frac{1}{M}
\sum_{m=1}^{M}
|T_{mn}|^2
=
1
\end{equation}

for every input segment $n$. This normalization is imposed separately for every transmission-matrix column in every generated realization. This normalization ensures unit mean intensity across the output
pixels for each transmission-matrix column. The resulting complex
transmission coefficients retain approximately zero mean and
approximately equal variances of $1/2$ in their real and
imaginary components.

Separately, the input field is normalized such that an all-ON
wavefront has unit total input power. Accordingly, each input
segment in the ON state is assigned a field amplitude
$1/\sqrt{N}$, so that

\begin{equation}
\sum_{n=1}^{N}
\left|
\frac{1}{\sqrt{N}}
\right|^2
=
1.
\end{equation}

A binary input wavefront containing $N'$ input segments in
the ON state therefore has total input power

\begin{equation}
P_{\mathrm{in}}
=
\frac{N'}{N}.
\end{equation}

The Hadamard, random, and canonical modulation procedures were implemented as described in Sec.~6\ref{sec:measurement_procedures}. For
global modulation, the two complementary input wavefronts associated with modulation pattern $n'$ were evaluated directly using the transmission matrix. For Hadamard modulation,

\begin{equation}
I_{mn'}^{+}
=
\left|
\frac{1}{\sqrt{N}}
\sum_{n:H_{n'n}>0}
T_{mn}
\right|^2,
\end{equation}

and

\begin{equation}
I_{mn'}^{-}
=
\left|
\frac{1}{\sqrt{N}}
\sum_{n:H_{n'n}<0}
T_{mn}
\right|^2.
\end{equation}

For random modulation,

\begin{equation}
I_{mn'}^{+}
=
\left|
\frac{1}{\sqrt{N}}
\sum_{n:R_{n'n}>0}
T_{mn}
\right|^2,
\end{equation}

and

\begin{equation}
I_{mn'}^{-}
=
\left|
\frac{1}{\sqrt{N}}
\sum_{n:R_{n'n}<0}
T_{mn}
\right|^2.
\end{equation}

The corresponding noise-free differential intensity was

\begin{equation}
\Delta I_{mn'}
=
I_{mn'}^{+}-I_{mn'}^{-}.
\end{equation}

For canonical modulation, the differential intensity was calculated directly for each input segment as

\begin{equation}
\Delta I_{mn}^{(\mathrm C)}
=
I_{mn}^{(2)}-I_{mn}^{(1)}.
\end{equation}

The canonical simulation was initialized with a random binary
input pattern containing $N/2$ segments in the ON state.
The segments were then visited sequentially, with the binary
state of each segment updated according to the measured local
differential intensity before proceeding to the next segment.

The same additive Gaussian measurement-noise model introduced in the main text was applied independently to every calculated intensity,

\begin{equation}
\widetilde{I}
=
I+\sigma\xi,
\end{equation}

where

\begin{equation}
\xi\sim\mathcal{N}(0,1).
\end{equation}

The main numerical comparisons as a function of $N$ were
performed under both noise-free ($\sigma=0$) and noisy
($\sigma=0.075$) conditions. The noisy differential intensities
were obtained from the corresponding noisy intensity measurements.

The global differential measurements were transformed to the input-segment domain using the procedures defined in Sec.~6\ref{sec:measurement_procedures}. The Hadamard basis was orthonormal, with $H_{n'n}=\pm1/\sqrt{N}$, whereas the random basis was normalized as $R_{n'n}=\pm1/\sqrt{N}$ and reconstructed using ridge-regularized inversion with $\lambda=0.05$ for the main numerical comparisons.

For Hadamard and random modulation, the final
state of each input segment was determined from the sign of the corresponding reconstructed differential intensity. For canonical modulation, the state was updated sequentially according to the measured local differential intensity. The optimized target intensity was then calculated directly from the transmission matrix as

\begin{equation}
I_{\mathrm{opt}}
=
\left|
\frac{1}{\sqrt{N}}
\sum_{n\in\mathrm{ON}}
T_{mn}
\right|^2,
\end{equation}

where the sum extends over the $N'$ input segments in the final ON state. The corresponding noisy optimized target intensity,
$\widetilde{I}_{\mathrm{opt}}$, was obtained by applying
the same additive Gaussian measurement-noise model.

The reference intensity was evaluated using independent scattering
realizations, following the procedure of
Akbulut \emph{et al.}~\cite{akbulut2011focusing}. For each optimized DMD pattern, the pattern was kept fixed while $1000$ independent complex Gaussian transmission vectors were generated at the target pixel. The target intensity was measured for each independent realization using the same noise model, and their mean was used as the reference intensity,

\begin{equation}
\widetilde{I}_{\mathrm{ref}}
=
\frac{1}{1000}
\sum_{q=1}^{1000}
\widetilde{I}_{\mathrm{ref}}^{(q)}.
\end{equation}

The same independent reference realizations were used for all three modulation methods, while the reference intensity was calculated separately for each optimized DMD pattern.

The numerical enhancement factor was calculated as

\begin{equation}
\eta
=
\frac{\widetilde{I}_{\mathrm{opt}}}
{\widetilde{I}_{\mathrm{ref}}}.
\end{equation}

For each value of $N$, $1000$ independent transmission-matrix
realizations were generated, with one central output pixel used
as the focusing target in each realization. For each realization,
$1000$ independent noise realizations were generated to determine
the mean $\mu_n$ and variance $\nu_n$ of the differential
intensity associated with each input segment. For global
modulation, these statistics were evaluated after transforming
the noisy differential measurements to the input-segment domain.
For local canonical modulation, the statistics were evaluated
for each pair of input patterns with the background field held
fixed during the repeated measurements.

These repeated measurements were used only to determine the
differential-intensity statistics, whereas a single noisy
realization was used for each binary decision during the
optimization. In addition, $1000$ independent scattering
realizations were used for each optimized DMD pattern to
determine the reference intensity. A fixed random-number seed
was used at the beginning of each noise condition.

\subsection{Numerical and experimental statistics of the number of ON input segments $N'$}
\label{sec:N_prime_stats}

\begin{figure}[H]
\centering
\includegraphics[width=\linewidth]{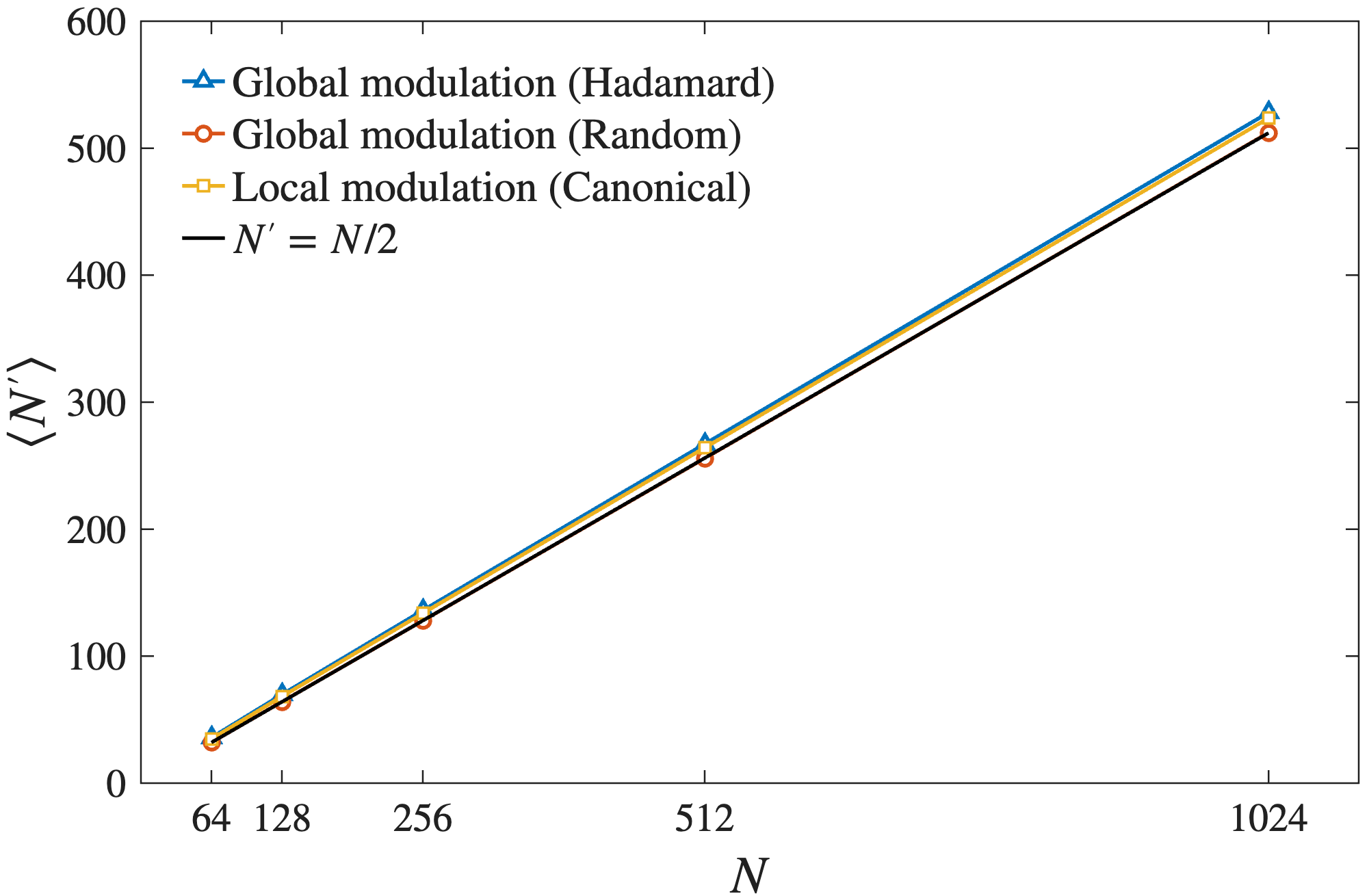}
\caption{Mean number of ON input segments, $\langle N'\rangle$,
as a function of the total number of controlled input segments $N$
for global Hadamard, global random, and local canonical modulation
under noise-free conditions. The mean was calculated over $1000$
independent focusing realizations for each $N$. The black solid
line represents $N'=N/2$.}
\label{fig:mean_Nprime_num}
\end{figure}

\begin{figure}[H]
\centering
\includegraphics[width=\linewidth]{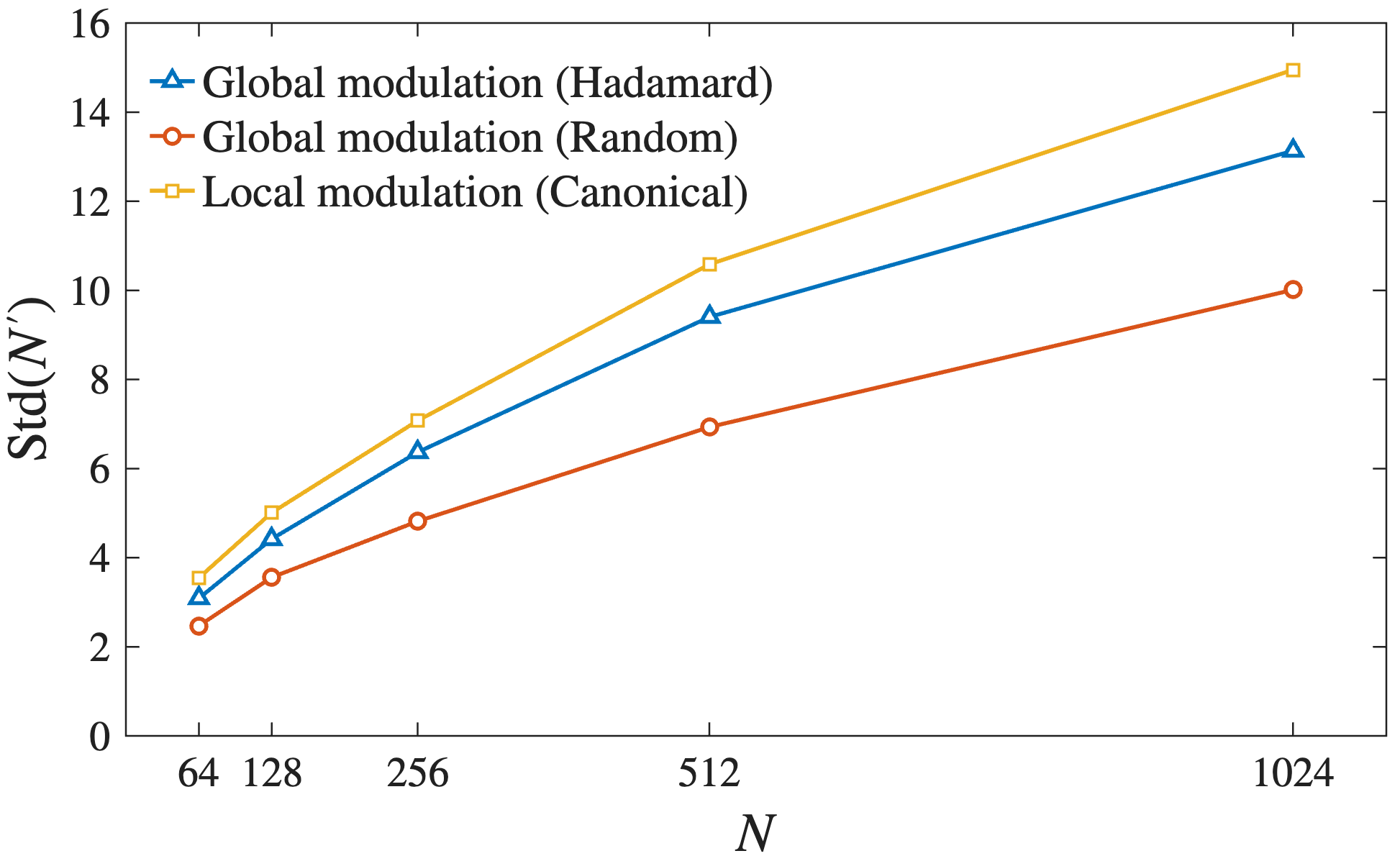}
\caption{Standard deviation of the number of ON input segments,
$\mathrm{Std}(N')$, as a function of the total number of controlled
input segments $N$ for global Hadamard, global random, and local
canonical modulation under noise-free conditions. The standard
deviation was calculated over $1000$ independent focusing
realizations for each $N$.}
\label{fig:std_Nprime_num}
\end{figure}

\begin{figure}[H]
\centering
\includegraphics[width=\linewidth]{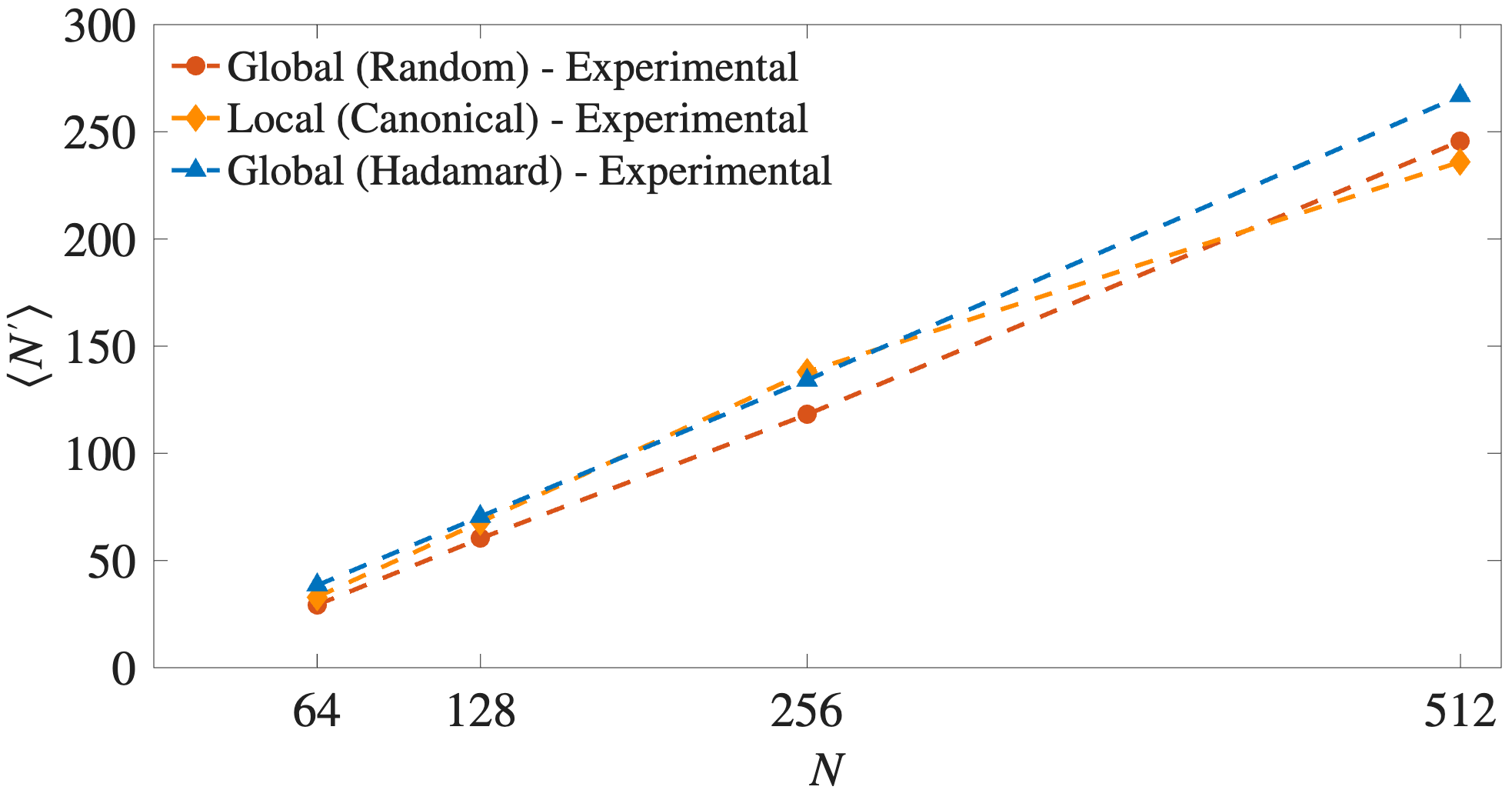}
\caption{Experimental number of ON input segments as a function
of the total number of controlled input segments $N$ for global
Hadamard, global random, and local canonical modulation.
For the two global modulation schemes, the mean number
$\langle N'\rangle$ was calculated over five independent focusing
realizations for each $N$. For local canonical modulation,
a single focusing realization is shown for each $N$.}
\label{fig:mean_Nprime_exp}
\end{figure}

\begin{figure}[H]
\centering
\includegraphics[width=\linewidth]{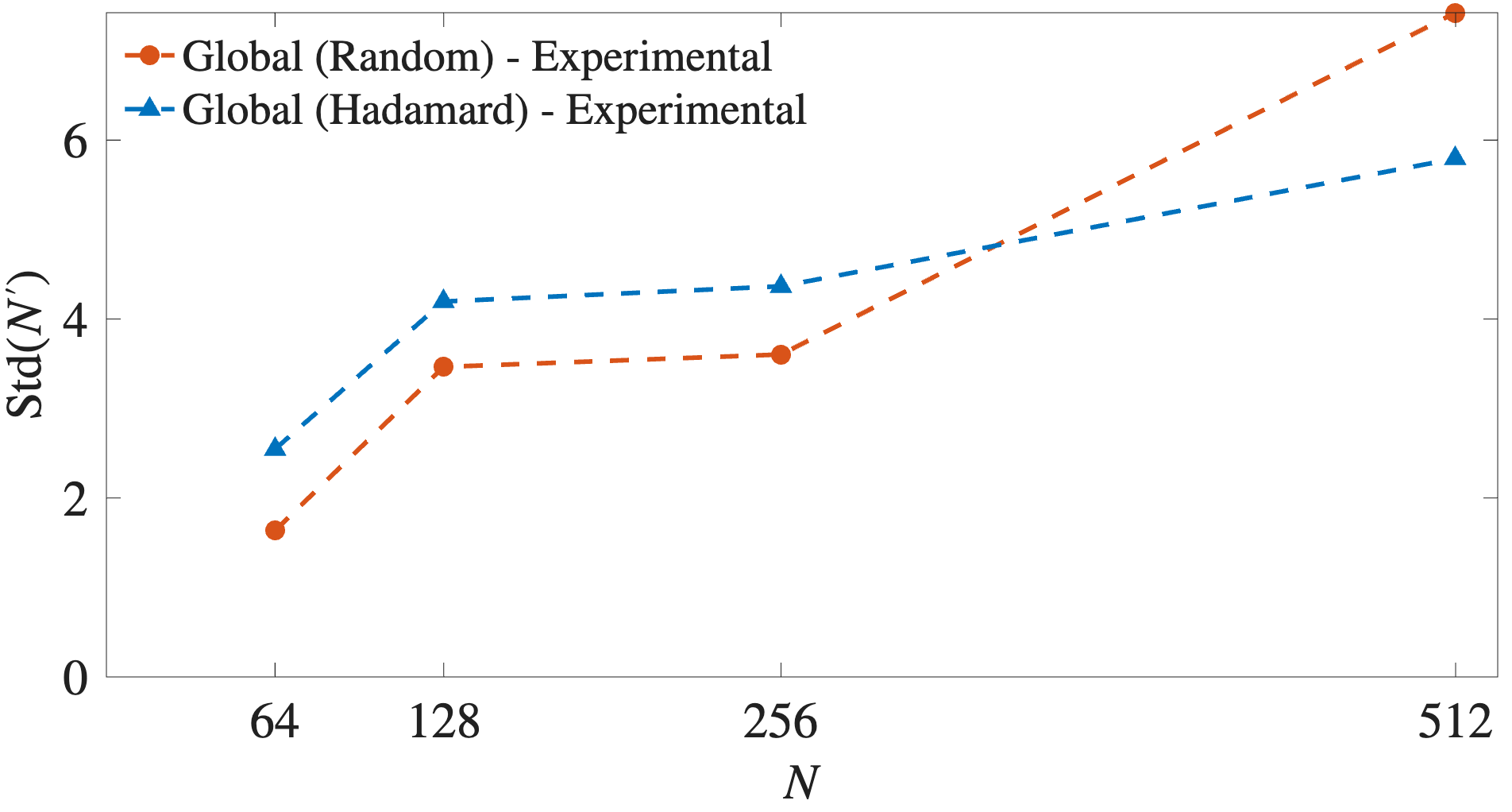}
\caption{Experimental standard deviation of the number of ON
input segments, $\mathrm{Std}(N')$, as a function of the total
number of controlled input segments $N$ for global Hadamard
and global random modulation. The standard deviation was
calculated over five independent focusing realizations
for each $N$.}
\label{fig:std_Nprime_exp}
\end{figure}

In the noise-free numerical simulations, the mean number of
input segments in the ON state, $\langle N'\rangle$, increases
approximately linearly with $N$ and remains close to $N/2$
for all three modulation schemes, as shown in
Fig.~\ref{fig:mean_Nprime_num}. Hadamard and canonical
modulation generally produce slightly higher values of
$\langle N'\rangle$, while random modulation remains closest to
$N/2$. The standard deviation of $N'$ increases with $N$ for
all three modulation schemes, with canonical modulation exhibiting
the largest fluctuations and random modulation the smallest,
as shown in Fig.~\ref{fig:std_Nprime_num}.

The corresponding experimental results are presented in
Figs.~\ref{fig:mean_Nprime_exp} and \ref{fig:std_Nprime_exp}.
The experimentally obtained number of ON input segments also
increases approximately linearly with $N$, with Hadamard
modulation generally producing higher mean values than random
modulation. The experimental standard deviation of $N'$ increases
with $N$ for both global modulation schemes. For local canonical
modulation, only one experimental focusing realization was
available for each value of $N$. Therefore, the corresponding
individual values of $N'$ are shown in
Fig.~\ref{fig:mean_Nprime_exp}, whereas only Hadamard and random
modulation are included in Fig.~\ref{fig:std_Nprime_exp}.

\textbf{Funding.} This work was supported by the TÜBİTAK 1001 Scientific and Technological Research Projects Funding Program under Grant No. 122F311, the TÜBİTAK 2247-A National Leaders Research Program under Grant No. 123C552, and the BAGEP Award of the Science Academy, funded by the Sevinç--Erdal İnönü Foundation.

\textbf{Acknowledgment.} The authors thank the late Can Güven for designing and fabricating the custom DMD mount used in the experiments, and Sarp Feykun Şener for his assistance in this process.

\textbf{Disclosures.} The authors declare no conflicts of interest.

\textbf{Data availability.} The data that support the findings of this study are available from the corresponding author upon reasonable request.

\bibliography{binary_amplitude_combined}

@article{chen2024high,
  title={High-speed generation of non-{R}ayleigh speckle},
  author={Chen, Binglin and Yuan, Jie and Li, Xianye and Peng, Xinglei and Sun, Baoqing},
  journal={Opt. Express},
  volume={32},
  number={7},
  pages={11952--11963},
  year={2024},
  publisher={Optica Publishing Group}
}

@article{yang2021anti,
  title={Anti-scattering light focusing by fast wavefront shaping based on multi-pixel encoded digital-micromirror device},
  author={Yang, Jiamiao and He, Qiaozhi and Liu, Linxian and Qu, Yuan and Shao, Rongjun and Song, Bowen and Zhao, Yanyu},
  journal={Light Sci. Appl.},
  volume={10},
  number={1},
  pages={149},
  year={2021},
  publisher={Nature Publishing Group UK London}
}

@article{gu2015digital,
  title={Digital micromirror device-based ultrafast pulse shaping for femtosecond laser},
  author={Gu, Chenglin and Zhang, Dapeng and Chang, Yina and Chen, Shih-Chi},
  journal={Opt. Lett.},
  volume={40},
  number={12},
  pages={2870--2873},
  year={2015},
  publisher={Optical Society of America}
}

@article{samanta2023controlling,
  title={Controlling the transmission of broadband light through scattering media using a digital micromirror device},
  author={Samanta, Rabisankar and Mujumdar, Sushil},
  journal={Opt. Lett.},
  volume={48},
  number={16},
  pages={4241--4244},
  year={2023},
  publisher={Optica Publishing Group}
}

@article{cheng2015high,
  title={High-speed femtosecond laser beam shaping based on binary holography using a digital micromirror device},
  author={Cheng, Jiyi and Gu, Chenglin and Zhang, Dapeng and Chen, Shih-Chi},
  journal={Opt. Lett.},
  volume={40},
  number={21},
  pages={4875--4878},
  year={2015},
  publisher={Optical Society of America}
}

@article{hu2020quantitative,
  title={Quantitative phase imaging based on wavefront correction of a digital micromirror device},
  author={Hu, Jing and Xie, Xiwei and Shen, Yibing},
  journal={Opt. Lett.},
  volume={45},
  number={18},
  pages={5036--5039},
  year={2020},
  publisher={Optical Society of America}
}

@article{mitchell2016high,
  title={High-speed spatial control of the intensity, phase and polarisation of vector beams using a digital micro-mirror device},
  author={Mitchell, Kevin J and Turtaev, Sergey and Padgett, Miles J and {\v{C}}i{\v{z}}m{\'a}r, Tom{\'a}{\v{s}} and Phillips, David B},
  journal={Opt. Express},
  volume={24},
  number={25},
  pages={29269--29282},
  year={2016},
  publisher={Optical Society of America}
}

@article{hoffmann2018kilohertz,
  title={Kilohertz binary phase modulator for pulsed laser sources using a digital micromirror device},
  author={Hoffmann, Maximilian and Papadopoulos, Ioannis N and Judkewitz, Benjamin},
  journal={Opt. Lett.},
  volume={43},
  number={1},
  pages={22--25},
  year={2018},
  publisher={Optical Society of America}
}

@article{gauthier2016direct,
  title={Direct imaging of a digital-micromirror device for configurable microscopic optical potentials},
  author={Gauthier, G and Lenton, I and McKay Parry, N and Baker, M and Davis, MJ and Rubinsztein-Dunlop, H and Neely, TW},
  journal={Optica},
  volume={3},
  number={10},
  pages={1136--1143},
  year={2016},
  publisher={Optical Society of America}
}

@article{gutierrez2024binary,
  title={Binary amplitude holograms for shaping complex light fields with digital micromirror devices},
  author={Guti{\'e}rrez-Cuevas, R and Popoff, S{\'e}bastien M},
  journal={J. Phys. Photonics},
  volume={6},
  number={4},
  pages={045022},
  year={2024},
  publisher={IOP Publishing}
}

@article{zheng2017digital,
  title={Digital micromirror device-based common-path quantitative phase imaging},
  author={Zheng, Cheng and Zhou, Renjie and Kuang, Cuifang and Zhao, Guangyuan and Yaqoob, Zahid and So, Peter TC},
  journal={Opt. Lett.},
  volume={42},
  number={7},
  pages={1448--1451},
  year={2017},
  publisher={Optical Society of America}
}

@article{wang2025compact,
  title={Compact full-field modulation of optical vector fields using a single digital micromirror device},
  author={Wang, Zhengyang and Wu, Daixuan and Shen, Yuecheng and Luo, Jiawei and Liang, Jiajun and Liang, Jiaming and Zhang, Zhiling and Xin, Hongbao and Qi, Dalong and Yao, Yunhua and others},
  journal={Opt. Lett.},
  volume={50},
  number={16},
  pages={5157--5160},
  year={2025},
  publisher={Optica Publishing Group}
}

@article{woo2022optimal,
  title={Optimal efficiency of focusing diffused light through scattering media with iterative wavefront shaping},
  author={Woo, Chi Man and Zhao, Qi and Zhong, Tianting and Li, Huanhao and Yu, Zhipeng and Lai, Puxiang},
  journal={APL Photonics},
  volume={7},
  number={4},
  year={2022},
  publisher={AIP Publishing}
}

@article{vellekoop2007focusing,
  title={Focusing coherent light through opaque strongly scattering media},
  author={Vellekoop, Ivo M and Mosk, Allard P},
  journal={Opt. Lett.},
  volume={32},
  number={16},
  pages={2309--2311},
  year={2007},
  publisher={Optical Society of America}
}

@article{mosk2012controlling,
  title={Controlling waves in space and time for imaging and focusing in complex media},
  author={Mosk, Allard P and Lagendijk, Ad and Lerosey, Geoffroy and Fink, Mathias},
  journal={Nat. Photonics},
  volume={6},
  number={5},
  pages={283--292},
  year={2012},
  publisher={Nature Publishing Group UK London}
}

@article{yu2015recent,
  title={Recent advances in wavefront shaping techniques for biomedical applications},
  author={Yu, H. and Park, J. and Lee, K. and Yoon, J. and Kim, K. and Lee, S. and Park, Y.},
  journal={Curr. Appl. Phys.},
  volume={15},
  pages={632-641},
  year={2015},
}

@article{vellekoop2015feedback,
  title={Feedback-based wavefront shaping},
  author={Vellekoop, Ivo M},
  journal={Opt. Express},
  volume={23},
  number={9},
  pages={12189--12206},
  year={2015},
  publisher={Optical Society of America}
}

@article{horstmeyer2015guidestar,
  title={Guidestar-assisted wavefront-shaping methods for focusing light into biological tissue},
  author={Horstmeyer, Roarke and Ruan, Haowen and Yang, Changhuei},
  journal={Nat. Photonics},
  volume={9},
  number={9},
  pages={563--571},
  year={2015},
  publisher={Nature Publishing Group UK London}
}

@article{rotter2017light,
  title={Light fields in complex media: mesoscopic scattering meets wave control},
  author={Rotter, Stefan and Gigan, Sylvain},
  journal={Rev. Mod. Phys.},
  volume={89},
  number={1},
  pages={015005},
  year={2017},
  publisher={APS}
}

@article{gigan2022roadmap,
  title={Roadmap on wavefront shaping and deep imaging in complex media},
  author={Gigan, Sylvain and Katz, Ori and De Aguiar, Hilton B and Andresen, Esben Ravn and Aubry, Alexandre and Bertolotti, Jacopo and Bossy, Emmanuel and Bouchet, Dorian and Brake, Joshua and Brasselet, Sophie and others},
  journal={J. Phys. Photonics},
  volume={4},
  number={4},
  pages={042501},
  year={2022},
  publisher={IOP Publishing}
}

@article{cao2022shaping,
  title={Shaping the propagation of light in complex media},
  author={Cao, Hui and Mosk, Allard Pieter and Rotter, Stefan},
  journal={Nat. Phys.},
  volume={18},
  number={9},
  pages={994--1007},
  year={2022},
  publisher={Nature Publishing Group UK London}
}

@article{amitonova2016high,
  title={High-resolution wavefront shaping with a photonic crystal fiber for multimode fiber imaging},
  author={Amitonova, Lyubov V and Descloux, Adrien and Petschulat, Joerg and Frosz, Michael H and Ahmed, Goran and Babic, Fehim and Jiang, Xin and Mosk, Allard P and Russell, Philip St J and Pinkse, Pepijn WH},
  journal={Opt. Lett.},
  volume={41},
  number={3},
  pages={497--500},
  year={2016},
  publisher={OSA}
}

@article{mastiani2024practical,
  title={Practical considerations for high-fidelity wavefront shaping experiments},
  author={Mastiani, Bahareh and Cox, Dani{\"e}l WS and Vellekoop, Ivo M},
  journal={J. Phys. Photonics},
  volume={6},
  number={3},
  pages={033003},
  year={2024},
  publisher={IOP Publishing}
}

@article{dremeau2015reference,
  title={Reference-less measurement of the transmission matrix of a highly scattering material using a {DMD} and phase retrieval techniques},
  author={Dr{\'e}meau, Ang{\'e}lique and Liutkus, Antoine and Martina, David and Katz, Ori and Sch{\"u}lke, Christophe and Krzakala, Florent and Gigan, Sylvain and Daudet, Laurent},
  journal={Opt. Express},
  volume={23},
  number={9},
  pages={11898--11911},
  year={2015},
  publisher={Optical Society of America}
}

@article{nam2020increasing,
  title={Increasing the enhancement factor for {DMD}-based wavefront shaping},
  author={Nam, Kibum and Park, Jung-Hoon},
  journal={Opt. Lett.},
  volume={45},
  number={13},
  pages={3381--3384},
  year={2020},
  publisher={Optical Society of America}
}

@article{vellekoop2008phase,
  title={Phase control algorithms for focusing light through turbid media},
  author={Vellekoop, Ivo Micha and Mosk, AP},
  journal={Opt. Commun.},
  volume={281},
  number={11},
  pages={3071--3080},
  year={2008},
  publisher={Elsevier}
}

@article{yilmaz2013optimal,
  title={Optimal control of light propagation through multiple-scattering media in the presence of noise},
  author={Y{\i}lmaz, Hasan and Vos, Willem L and Mosk, Allard P},
  journal={Biomed. Opt. Express},
  volume={4},
  number={9},
  pages={1759--1768},
  year={2013},
  publisher={Optical Society of America}
}

@article{mastiani2021noise,
  title={Noise-tolerant wavefront shaping in a {H}adamard basis},
  author={Mastiani, Bahareh and Vellekoop, Ivo M},
  journal={Opt. Express},
  volume={29},
  number={11},
  pages={17534--17541},
  year={2021},
  publisher={Optical Society of America}
}

@article{akbulut2011focusing,
  title={Focusing light through random photonic media by binary amplitude modulation},
  author={Akbulut, Duygu and Huisman, Thomas J and van Putten, Elbert G and Vos, Willem L and Mosk, Allard P},
  journal={Opt. Express},
  volume={19},
  number={5},
  pages={4017--4029},
  year={2011},
  publisher={Optical Society of America}
}

@article{ammar2025upper,
  title={Upper bounds on focusing light through multimode fibers},
  author={Ammar, Amna and {\c{S}}ener, Sarp Feykun and Ercan, Mert and Y{\i}lmaz, Hasan},
  journal={Phys. Rev. Appl.},
  volume={24},
  number={5},
  pages={054006},
  year={2025},
  publisher={APS}
}

@article{schehr2026largest,
  title={Largest eigenvalue statistics of wavefront shaping in complex scattering media},
  author={Schehr, Gr{\'e}gory and Y{\i}lmaz, Hasan},
  journal={Nat. Commun.},
  volume={17},
  number={1},
  pages={10129},
  year={2026},
  publisher={Nature Publishing Group}
}

@article{hsu2017correlation,
  title={Correlation-enhanced control of wave focusing in disordered media},
  author={Hsu, Chia Wei and Liew, Seng Fatt and Goetschy, Arthur and Cao, Hui and Douglas Stone, A},
  journal={Nat. Phys.},
  volume={13},
  number={5},
  pages={497--502},
  year={2017},
  publisher={Nature Publishing Group UK London}
}

@article{zhao2019vector,
  title={Vector focusing through highly scattering media via binary amplitude modulation},
  author={Zhao, Qian and Wang, Zi-Qiang and Yu, Pan-Pan and Li, Yin-Mei and Gong, Lei},
  journal={Appl. Phys. Express},
  volume={12},
  number={6},
  pages={062002},
  year={2019},
  publisher={IOP Publishing}
}

@article{conkey2012high,
  title={High-speed scattering medium characterization with application to focusing light through turbid media},
  author={Conkey, Donald B and Caravaca-Aguirre, Antonio M and Piestun, Rafael},
  journal={Opt. Express},
  volume={20},
  number={2},
  pages={1733--1740},
  year={2012},
  publisher={Optical Society of America}
}

@article{kim2014implementing,
  title={Implementing transmission eigenchannels of disordered media by a binary-control digital micromirror device},
  author={Kim, Donggyu and Choi, Wonjun and Kim, Moonseok and Moon, Jungho and Seo, Keumyoung and Ju, Sanghyun and Choi, Wonshik},
  journal={Opt. Commun.},
  volume={330},
  pages={35--39},
  year={2014},
  publisher={Elsevier}
}

@article{tao2015high,
  title={High-speed scanning interferometric focusing by fast measurement of binary transmission matrix for channel demixing},
  author={Tao, Xiaodong and Bodington, Dare and Reinig, Marc and Kubby, Joel},
  journal={Opt. Express},
  volume={23},
  number={11},
  pages={14168--14187},
  year={2015},
  publisher={Optical Society of America}
}

@article{wei2026millisecond,
  title={Millisecond vectorial wave-front shaping through scattering media via full transmission-matrix measurement},
  author={Wei, Tengteng and Wang, Zhengyang and Shen, Yuecheng and Luo, Jiawei and Wu, Daixuan and Qi, Dalong and Yao, Yunhua and Deng, Lianzhong and Zhang, Shian},
  journal={Phys. Rev. Appl.},
  volume={25},
  number={6},
  pages={064049},
  year={2026},
  publisher={APS}
}

@article{ayoub2021high,
  title={High speed, complex wavefront shaping using the digital micro-mirror device},
  author={Ayoub, Ahmed B and Psaltis, Demetri},
  journal={Sci. Rep.},
  volume={11},
  number={1},
  pages={18837},
  year={2021},
  publisher={Nature Publishing Group UK London}
}

@article{liu2021high,
  title={High-contrast light focusing through scattering media with multi-pixel encoding},
  author={Liu, Linxian and Ma, Kui and Qu, Yuan and He, Qiaozhi and Shao, Rongjun and Chen, Cheng and Yang, Jiamiao},
  journal={Appl. Phys. Express},
  volume={14},
  number={9},
  pages={092009},
  year={2021},
  publisher={IOP Publishing}
}

@article{shibukawa2024large,
  title={Large-volume focus control at 10 {MHz} refresh rate via fast line-scanning amplitude-encoded scattering-assisted holography},
  author={Shibukawa, Atsushi and Higuchi, Ryota and Song, Gookho and Mikami, Hideharu and Sudo, Yuki and Jang, Mooseok},
  journal={Nat. Commun.},
  volume={15},
  number={1},
  pages={2926},
  year={2024},
  publisher={Nature Publishing Group UK London}
}

@article{yu2017ultrahigh,
  title={Ultrahigh enhancement of light focusing through disordered media controlled by mega-pixel modes},
  author={Yu, HyeonSeung and Lee, KyeoReh and Park, YongKeun},
  journal={Opt. Express},
  volume={25},
  number={7},
  pages={8036--8047},
  year={2017},
  publisher={Optical Society of America}
}

@article{yu2024high,
  title={High-fidelity and high-speed wavefront shaping by leveraging complex media},
  author={Yu, Li-Yu and You, Sixian},
  journal={Sci. Adv.},
  volume={10},
  number={27},
  pages={eadn2846},
  year={2024},
  publisher={American Association for the Advancement of Science}
}

@article{turtaev2017comparison,
  title={Comparison of nematic liquid-crystal and {DMD} based spatial light modulation in complex photonics},
  author={Turtaev, Sergey and Leite, Ivo T and Mitchell, Kevin J and Padgett, Miles J and Phillips, David B and {\v{C}}i{\v{z}}m{\'a}r, Tom{\'a}{\v{s}}},
  journal={Opt. Express},
  volume={25},
  number={24},
  pages={29874--29884},
  year={2017},
  publisher={Optical Society of America}
}

@article{jang2017optical,
  title={Optical phase conjugation with less than a photon per degree of freedom},
  author={Jang, Mooseok and Yang, C and Vellekoop, I. M.},
  journal={Phys. Rev. Lett.},
  volume={118},
  number={9},
  pages={093902},
  year={2017},
  publisher={APS}
}

@article{zhao2021focusing,
  title={Focusing light through multimode fibres using a digital micromirror device: a comparison study of non-holographic approaches},
  author={Zhao, Tianrui and Ourselin, Sebastien and Vercauteren, Tom and Xia, Wenfeng},
  journal={Opt. Express},
  volume={29},
  number={10},
  pages={14269--14281},
  year={2021},
  publisher={Optical Society of America}
}

@article{caravaca2013real,
  title={Real-time resilient focusing through a bending multimode fiber},
  author={Caravaca-Aguirre, Antonio M and Niv, Eyal and Conkey, Donald B and Piestun, Rafael},
  journal={Opt. Express},
  volume={21},
  number={10},
  pages={12881--12887},
  year={2013},
  publisher={Optical Society of America}
}

@article{geng2019high,
  title={High-speed focusing and scanning light through a multimode fiber based on binary amplitude-only modulation parallel coordinate algorithm},
  author={Geng, Yi and Zhao, Guangzhi and Chen, Hui and Xu, Chengfang and Zhuang, Bin and Ren, Liyong},
  journal={Appl. Phys. B},
  volume={125},
  number={5},
  pages={83},
  year={2019},
  publisher={Springer}
}

@article{gomes2022near,
  title={Near perfect focusing through multimode fibres},
  author={Gomes, Andr{\'e} D and Turtaev, Sergey and Du, Yang and {\v{C}}i{\v{z}}m{\'a}r, Tom{\'a}{\v{s}}},
  journal={Opt. Express},
  volume={30},
  number={7},
  pages={10645--10663},
  year={2022},
  publisher={Optica Publishing Group}
}

@article{zhao2021high,
  title={High-speed photoacoustic-guided wavefront shaping for focusing light in scattering media},
  author={Zhao, Tianrui and Ourselin, Sebastien and Vercauteren, Tom and Xia, Wenfeng},
  journal={Opt. Lett.},
  volume={46},
  number={5},
  pages={1165--1168},
  year={2021},
  publisher={Optical Society of America}
}

@article{wang2015focusing,
  title={Focusing through dynamic tissue with millisecond digital optical phase conjugation},
  author={Wang, Daifa and Zhou, Edward Haojiang and Brake, Joshua and Ruan, Haowen and Jang, Mooseok and Yang, Changhuei},
  journal={Optica},
  volume={2},
  number={8},
  pages={728--735},
  year={2015},
  publisher={Optical Society of America}
}

@article{guo2025rapid,
  title={Rapid focusing of light through turbid water based on a digital micromirror device},
  author={Guo, Cuixia and Zou, Zhanghuang and Liu, Yu and Yu, Min and Huang, Feng},
  journal={Appl. Opt.},
  volume={64},
  number={4},
  pages={917--926},
  year={2025},
  publisher={Optica Publishing Group}
}

@article{popoff2010measuring,
  title={Measuring the Transmission Matrix in Optics: An Approach to the Study and Control of Light Propagation in Disordered Media},
  author={Popoff, S{\'e}bastien M and Lerosey, Geoffroy and Carminati, R{\'e}mi and Fink, Mathias and Boccara, Albert Claude and Gigan, Sylvain},
  journal={Phys. Rev. Lett.},
  volume={104},
  number={10},
  pages={100601},
  year={2010},
  publisher={APS}
}

@article{popoff2011controlling,
  title={Controlling light through optical disordered media: transmission matrix approach},
  author={Popoff, S{\'e}bastien M and Lerosey, Geoffroy and Fink, Mathias and Boccara, Albert Claude and Gigan, Sylvain},
  journal={New J. Phys.},
  volume={13},
  number={12},
  pages={123021},
  year={2011},
  publisher={IOP Publishing}
}

@article{mouthaan2022effects,
  title={Effects of measurement noise on the construction of a transmission matrix},
  author={Mouthaan, Ralf and Christopher, Peter J and Kadis, Andrew and Gordon, George SD and Wilkinson, Timothy D and Euser, Tijmen G},
  journal={J. Opt. Soc. Am. A},
  volume={39},
  number={11},
  pages={2026--2034},
  year={2022},
  publisher={Optica Publishing Group}
}

@article{scheidt2022comparison,
  title={Comparison between {H}adamard and canonical bases for in situ wavefront correction and the effect of ordering in compressive sensing},
  author={Scheidt, Dennis and Quinto-Su, Pedro A},
  journal={J. Opt. Soc. Am. A},
  volume={40},
  number={1},
  pages={45--52},
  year={2022},
  publisher={Optica Publishing Group}
}

@article{goorden2014superpixel,
  title={Superpixel-based spatial amplitude and phase modulation using a digital micromirror device},
  author={Goorden, Sebastianus A and Bertolotti, Jacopo and Mosk, Allard P},
  journal={Opt. Express},
  volume={22},
  number={15},
  pages={17999--18009},
  year={2014},
  publisher={Optical Society of America}
}

@article{wang2025coded,
  title={Coded self-referencing wavefront shaping for fast dynamic scattering control},
  author={Wang, Zhengyang and Wu, Daixuan and Shen, Yuecheng and Luo, Jiawei and Liang, Jiajun and Liang, Jiaming and Zhang, Zhiling and Qi, Dalong and Yao, Yunhua and Deng, Lianzhong and others},
  journal={Adv. Imaging},
  volume={2},
  number={1},
  pages={011002},
  year={2025}
}

@article{Williamson1947,
  author  = {Williamson, John},
  title   = {Note on {Hadamard's} Determinant Theorem},
  journal = {Bull. Am. Math. Soc.},
  volume  = {53},
  number  = {6},
  pages   = {608--613},
  year    = {1947},
  doi     = {10.1090/S0002-9904-1947-08853-4}
}

@article{Hedayat1978,
  author  = {Hedayat, A. and Wallis, W. D.},
  title   = {Hadamard Matrices and Their Applications},
  journal = {Ann. Stat.},
  volume  = {6},
  number  = {6},
  pages   = {1184--1238},
  year    = {1978},
  doi     = {10.1214/aos/1176344370}
}

@article{yi2020hadamard,
  title={Hadamard transform-based hyperspectral imaging using a single-pixel detector},
  author={Yi, Qi and Heng, Lim Zi and Liang, Li and Guangcan, Zhou and Siong, Chau Fook and Guangya, Zhou},
  journal={Opt. Express},
  volume={28},
  number={11},
  pages={16126--16139},
  year={2020},
  publisher={Optical Society of America}
}

@article{xu2017snr,
  title={{SNR} analysis and {Hadamard} mask modification of {DMD} {Hadamard} Transform Near-Infrared spectrometer},
  author={Xu, Jia-lin and Liu, Hua and Lin, Chun-bo and Sun, Qiang},
  journal={Opt. Commun.},
  volume={383},
  pages={250--254},
  year={2017},
  publisher={Elsevier}
}

@article{meng2026large,
  title={Large-scale light shaping through scattering media via field--task-observable covariance},
  author={Meng, Chengyuan and Zhao, Ying and Wang, Qingyuan and Deng, Xin and Zhang, Chengyi and Zeng, Yuqiao and Zhao, Zelin and He, Muwen and Peng, Ruimiao and Qin, Jun and others},
  journal={Optica},
  volume={13},
  number={10},
  pages={2013--2027},
  year={2026},
  publisher={Optica Publishing Group}
}

@article{yu2023ultrahigh,
  title={Ultrahigh-density {3D} holographic projection by scattering-assisted dynamic holography},
  author={Yu, Panpan and Liu, Yifan and Wang, Ziqiang and Liang, Jinyang and Liu, Xingsi and Li, Yinmei and Qiu, Chengwei and Gong, Lei},
  journal={Optica},
  volume={10},
  number={4},
  pages={481--490},
  year={2023},
  publisher={Optica Publishing Group}
}

\end{document}